%% file: Manuscript.tex
\documentclass[aps,prl,twocolumn,superscriptaddress,longbibliography,nofootinbib,secnumarabic]{revtex4-2}

\usepackage[T1]{fontenc}

\usepackage[utf8]{inputenc}

\usepackage[english]{babel}   

\usepackage{lmodern}

\usepackage{amsmath,amssymb,amsthm,bm,bbm,mathrsfs}

\usepackage{siunitx}

\usepackage{xspace}

\usepackage{graphicx}

\usepackage{hyperref}

\usepackage{braket}

\usepackage{physics}        

\usepackage{enumitem}       

\usepackage{times}

\usepackage{siunitx}  

\usepackage{listings}

\usepackage{xcolor} 

\usepackage{mathtools }

\usepackage{tabularx}

\usepackage{tabularray}

\usepackage{threeparttable}

\usepackage{orcidlink} 

\usepackage{tcolorbox}

\usepackage{booktabs}

\hypersetup{colorlinks=true,citecolor=blue,linkcolor=blue,urlcolor=blue}

\newcommand{\letterfigure}[2]{%

  \IfFileExists{#1}{\includegraphics[width=#2]{#1}}{%

    \fbox{\parbox[c][0.20\textheight][c]{0.94\columnwidth}{%

      \centering\texttt{\detokenize{#1}}\\[1ex]Figure placeholder}}}}

\definecolor{revisionpurple}{HTML}{7851A9}
\newcommand{\revi}[1]{{\color{black}#1}}
\begin{document}

\title{Quantum Geometry of a Cloak}

\author{Mohamed Hatifi\,\orcidlink{0009-0005-3368-2751}} \email{hatifi@fresnel.fr}  \email{mohamed.hatifi@ipb.ac.rs} \affiliation{Aix Marseille Univ, CNRS, Centrale M\'editerran\'ee, Institut Fresnel, Marseille, France}
\affiliation{Photonics Center, Institute of Physics, University of Belgrade, Pregrevica 118,
11080 Belgrade, Serbia}

\begin{abstract}
\revi{We construct an ideal transformed flexural reservoir whose Green operator dynamically decouples its interior from the exterior. The interaction between any two emitters beyond the cloak remains exactly that of the homogeneous plate.} Two antipodal emitters therefore communicate across the geometrical shadow of the hidden region as though the cloak were absent. As a ring of physically separated emitters approaches the inner boundary, the same transformation contracts it to a single point in the reservoir geometry. In this limit, one collective excitation remains radiatively bright while all orthogonal single-excitation modes become dark. \revi{For a Bell pair initially shared across the boundary}, local exterior emission transfers entanglement and Bell nonlocality from matter to outgoing radiation without flexural-bath-mediated signaling across the boundary.
\end{abstract}

\maketitle
\paragraph{Introduction.---}

\revi{A shared environment can make spatially separated quantum emitters exchange excitations and radiate collectively \cite{dicke1954,lehmberg1970}. Emission amplitudes from different emitters can reinforce or cancel one another, producing collective excitations with enhanced or suppressed decay. The strength of these effects depends on the field connecting the emitters and can be controlled through the geometry and dispersion of a structured reservoir \cite{gonzaleztudela2017,gonzaleztudela2017a,ren2024,hatifi2026f}. Changing that field to control a single ensemble can also alter interactions elsewhere in the network. We ask whether a bounded structure can modify collective emission near a protected region without altering interactions between emitters outside it.} 
\\ \indent \revi{An ideal transformation cloak redirects waves around a hidden core and restores the exterior wavefront \cite{pendry2006}. For flexural waves in thin plates, coordinate transformations have led to theoretical cloak designs and experimental demonstrations \cite{farhat2009,farhat2009a,stenger2012,colquitt2014,brun2014}. Quantum studies of electromagnetic cloaking structures have also examined spontaneous emission and entanglement between emitters \cite{zhang2016,morshedbehbahani2016,amooghorban2017,migueltorcal2022}. Recovering an exterior wavefront does not by itself determine how emitters on opposite sides of the inner boundary interact, or how emitters within the cloak radiate together.} \revi{These interactions are determined by the source-to-source Green function, which gives the response at one emitter to a source at another \cite{dung2002,wubs2004,scheel2008}. For the core to be isolated, a source on either side of its boundary must produce no response on the other. Exterior interactions remain unchanged if the Green function between every pair of points beyond the cloak retains its homogeneous-plate value. In a flexural cloak, these requirements depend on how fields are matched at the singular inner boundary \cite{jones2015,golgoon2021}. The inner interface must therefore be specified together with the transformed plate equation.}
\\ \indent \revi{Here, we construct an ideal transformed Kirchhoff--Love reservoir and specify its allowed finite-energy fields. We choose an inner interface with no coupling between the core and its surroundings. The resulting Green operator isolates the core and exactly preserves the homogeneous-plate interaction between every pair of emitters beyond the cloak.} \revi{Within the annulus, the same transformation makes the Green function depend on distances in the original homogeneous plate. A ring of identical emitters approaching the inner boundary corresponds there to a circle whose radius tends to zero, although the physical ring retains a finite circumference. The reservoir therefore sees the emitters approach a common position. In the vacuum weak-coupling Markov regime, only the symmetric single excitation radiates; emission amplitudes cancel for all orthogonal single-excitation states. For a uniformly spaced ring, we derive the exact angular-mode spectrum and the powers with which the normalized radiative widths vanish near the boundary.} \revi{An isolated core can still share entanglement with an exterior emitter \cite{einstein1935,horodecki2009}. We follow a Bell pair initially shared across the boundary, with the interior qubit long-lived as the exterior qubit emits into the reservoir vacuum. Local emission transfers entanglement to the outgoing field without changing the interior reduced state \cite{lopez2008}. In the long-time limit, the interior qubit and emitted wave packet become maximally entangled. Coherent, mode-selective measurements can reveal the corresponding transfer of Bell nonlocality \cite{hessmo2004}. The information-horizon analogy concerns this redistribution of pre-existing correlations shared across an inaccessible boundary \cite{page1993,braunstein2013}, with no flexural-bath-mediated signaling through it.}

\paragraph{Flexural reservoir and emitter dynamics.---}

\begin{figure}[t]

 \centering

 \letterfigure{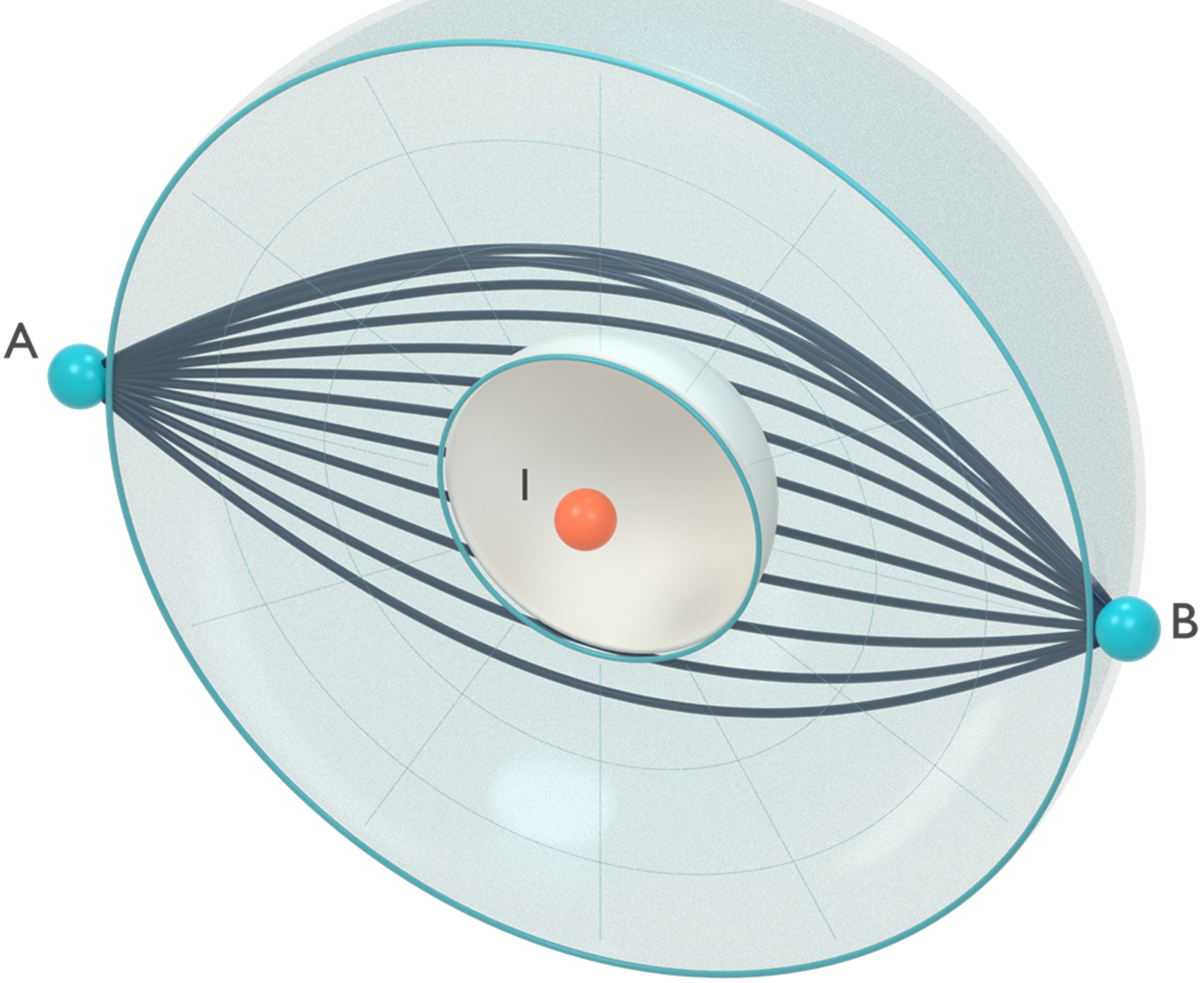}{0.92\columnwidth}

\caption{\textbf{Isolation without an exterior quantum shadow.} Perspective rendering of the circular transformation cloak studied in this Letter. \revi{The chosen inner interface decouples emitter $I$ from the exterior flexural reservoir.} Antipodal exterior emitters $A$ and $B$ retain \revi{their homogeneous-plate interaction even though the chord joining them crosses the core.} The dark curves schematically depict the exterior reservoir response redirected around the core.}

 \label{fig:cloak_geometry}

\end{figure}

We consider identical two-level probes coupled to the flexural modes of an infinite isotropic Kirchhoff--Love plate. The plate acts as their shared two-dimensional reservoir and is characterized by its bending stiffness $D$ and areal mass density $\mu$. The complex displacement amplitude under a transverse force density $f$ satisfies \cite{leissa1969}
\begin{equation}
\left(D\nabla^4-\mu\omega^2\right)u=f,
\qquad k(\omega)^4=\frac{\mu\omega^2}{D},
\label{eq:KL}
\end{equation}
so the flexural dispersion is quadratic, $\omega=\sqrt{D/\mu}\,k^2$. Its retarded point-force Green function is \cite{norris1995,bourgeois2020}
\begin{equation}
G_0(R;\omega)=\frac{i}{8Dk(\omega)^2}
\left[H_0^{(1)}(k(\omega)R)-H_0^{(1)}(ik(\omega)R)\right].
\label{eq:G0}
\end{equation}
Here $R=|\bm r-\bm r'|$, $H_0^{(1)}$ is the Hankel function of the first kind and order zero, and the physical displacement is $\operatorname{Re}[u(\bm r;\omega)e^{-i\omega t}]$. The first term in Eq.~\eqref{eq:G0} is propagating and the second $H_0^{(1)}[ik(\omega)R]=2K_0[k(\omega)R]/(\pi i)$ supplies the evanescent response through the modified Bessel function $K_0$ \cite{olver2010,brun2014}. \revi{The probes have transition frequency $\omega_0$ and couple locally to the scalar displacement field. We treat their collective spontaneous-emission dynamics in the zero-temperature Born--Markov regime \cite{lehmberg1970,breuer2002}.} Writing $\sigma_j^\pm$ for the probe ladder operators, the resonant interaction is
\begin{equation}
H_{\mathrm{int}}=\hbar\lambda\sum_j\left[
\sigma_j^+\hat u^{(+)}(\bm r_j)+
\sigma_j^-\hat u^{(-)}(\bm r_j)\right].
\label{eq:Hint}
\end{equation}
\revi{The coupling strength $\lambda$ has units of frequency per displacement. The positive-frequency field $\hat u^{(+)}$ contains the mode annihilation operators, and $\hat u^{(-)}=[\hat u^{(+)}]^\dagger$. To calculate the coherent exchange, we also include virtual processes from the counter-rotating terms of the full linear interaction before applying the secular approximation to the reduced dynamics} \cite{dung2002,SupplementalMaterial}. \revi{We write the exchange Hamiltonian as} $H_{\mathrm{ex}}=-\hbar\sum_{j\ne n}\Omega_{jn}\sigma_j^+\sigma_n^-$. \revi{For a reservoir with retarded displacement Green function $G$, the dissipative and reactive coupling matrices are \cite{dung2002,wubs2004,scheel2008}}
\begin{equation}
\gamma_{jn}=2\mathcal A\operatorname{Im}G(\bm r_j,\bm r_n;\omega_0),
\quad
\Omega_{jn}=\mathcal A\operatorname{Re}G(\bm r_j,\bm r_n;\omega_0).
\label{eq:GreenRates}
\end{equation}
The positive constant $\mathcal A$ contains the microscopic coupling and field normalization; the local reactive shift is absorbed into the renormalized transition frequency. Equation~\eqref{eq:GreenRates} describes the flexural contribution to the probe dynamics; relaxation and dephasing through untransformed electromagnetic or material environments are assumed negligible on the time scale considered. \revi{Quantization and the master-equation reduction are given in the Supplemental Material \cite{SupplementalMaterial}.} \revi{Figure~\ref{fig:cloak_geometry} shows the cloak geometry and emitter arrangement considered below.}

\paragraph{Transformation-induced factorization.---}

Let $\bm X=(\varrho,\Theta)$ denote coordinates in the virtual homogeneous plate and $\bm x=(r,\theta)$ coordinates in the physical plate. \revi{The cloak has inner radius $a$ and outer radius $b$, with $0<a<b$.} The radial transformation \cite{pendry2006,brun2014}
\begin{equation}
(r,\theta)=F(\varrho,\Theta)=
\begin{cases}
\left(a+\dfrac{b-a}{b}\varrho,\Theta\right),&0<\varrho<b,\\[1.0ex]
(\varrho,\Theta),&\varrho\ge b,
\end{cases}
\label{eq:map}
\end{equation}
\revi{maps the punctured virtual disk $0<\varrho<b$ onto the physical annulus $a<r<b$ and leaves the homogeneous exterior $r\ge b$ unchanged. The limit $\varrho\to0$ corresponds to the inner boundary $r=a$.} The disk $r<a$ lies outside the image of the transformed virtual domain and constitutes a separate physical region whose connection to the annulus \revi{depends on the interface conditions imposed at $r=a$.} We define the ideal flexural cloak by the exact push-forward of Eq.~\eqref{eq:KL}, including the anisotropic rigidity and the lower-order prestress and body-force terms generated by the fourth-order transformation \cite{colquitt2014,brun2014}.

For a singular fourth-order transformation, the material coefficients alone do not completely specify the reservoir; the operator domain and inner interface conditions must also be fixed \cite{jones2015,golgoon2021}. We adopt the decoupled finite-energy radiative realization specified in the Supplemental Material \cite{SupplementalMaterial}. In this realization, the interface form is chosen to contain no term coupling the interior and exterior fields. The corresponding operator domain therefore decomposes into \revi{the core $r<a$ and the exterior $r>a$, which includes the cloak annulus,} with no flexural flux transferred between them. Propagation in the exterior remains the coordinate image of propagation in the virtual homogeneous plate. \revi{The associated field map acts as $(U_F\psi)(\bm x)=\psi(F^{-1}(\bm x))$ and is unitary with respect to the transformed measure.} The retarded Green operator factorizes as
\begin{equation}
G_{\mathrm{cl}}(\omega)=G_{\mathrm{in}}(\omega)\oplus U_FG_0(\omega)U_F^{-1}.
\label{eq:block}
\end{equation}
\revi{Here $G_{\mathrm{in}}$ is the core Green operator, and $\oplus$ denotes the direct sum of the two independent reservoir regions.}

\revi{The transformed measure, finite-energy operator realization, and Green-operator factorization are specified in the Supplemental Material \cite{SupplementalMaterial}.} Since $F$ acts as the identity at source and observation points beyond the cloak, Eq.~\eqref{eq:block} yields
\begin{equation}
G_{\mathrm{in,out}}=G_{\mathrm{out,in}}=0,
\quad
G_{AB}^{\mathrm{cl}}=G_0(|\bm r_A-\bm r_B|),
\label{eq:twoidentities}
\end{equation}
with $r_A,r_B>b$. The vanishing cross blocks eliminate flexural-bath-mediated coupling across the inner boundary. \revi{For emitters in the homogeneous region $r>b$, the second identity preserves the full reservoir-mediated interaction.}

\paragraph{Shadowless exterior quantum links.---}

The second identity in Eq.~\eqref{eq:twoidentities} allows the interaction between any two emitters beyond the cloak to be evaluated directly from the homogeneous Green function. Let $\gamma_0=\gamma_{AA}=\gamma_{BB}$ be their individual flexural decay rate, let $k_0=k(\omega_0)$, and define $q=k_0R_{AB}$, \revi{where $R_{AB}=|\bm r_A-\bm r_B|$.} Equations~\eqref{eq:G0} and \eqref{eq:GreenRates} give
\begin{equation}
g(q)\equiv\frac{\gamma_{AB}}{\gamma_0}=J_0(q),
\quad
\xi(q)\equiv\frac{\Omega_{AB}}{\gamma_0}
=-\frac12\left[Y_0(q)+\frac{2}{\pi}K_0(q)\right].
\label{eq:kernels}
\end{equation}
Here $J_0$ and $Y_0$ are Bessel functions of the first and second kinds, respectively, and $K_0$ is the modified Bessel function introduced below Eq.~\eqref{eq:G0}. For two emitters at the same radius $r_0>b$ and angular separation $0\leq\Delta\theta\leq\pi$, their chord gives $q=2k_0r_0\sin(\Delta\theta/2)$. The antipodal configuration corresponds to $q=2k_0r_0$, even though the chord joining the emitters crosses the hidden region.

The symmetric and antisymmetric single-excitation states \revi{$|\pm\rangle=(|e_Ag_B\rangle\pm|g_Ae_B\rangle)/\sqrt2$} decay at the rates $\gamma_\pm/\gamma_0=1\pm g(q)$ and acquire opposite exchange phases. \revi{An excitation initially localized in $A$ is an equal superposition of these states, with amplitudes that cancel at $B$. Different decay rates or phase shifts change this interference and allow a receiver population to develop.} For the initial state $|e_Ag_B\rangle$ and dimensionless time $\tau=\gamma_0t$, the receiver population and pair concurrence, \revi{which measures entanglement between the emitters \cite{wootters1998},} are
\begin{align}
P_B(\tau)&=\frac{e^{-\tau}}{2}\left[\cosh(g\tau)-\cos(2\xi\tau)\right],\nonumber\\
C_{AB}(\tau)&=e^{-\tau}\sqrt{\sinh^2(g\tau)+\sin^2(2\xi\tau)}.
\label{eq:linkdynamics}
\end{align}
The hyperbolic contributions originate from the unequal collective decay rates. On the other hand, the oscillatory contributions originate from coherent exchange. Since both kernels retain their homogeneous values, the complete response of an antipodal receiver is exactly the response it would exhibit if the cloaked region were absent.

\begin{figure}[t]

\centering

\letterfigure{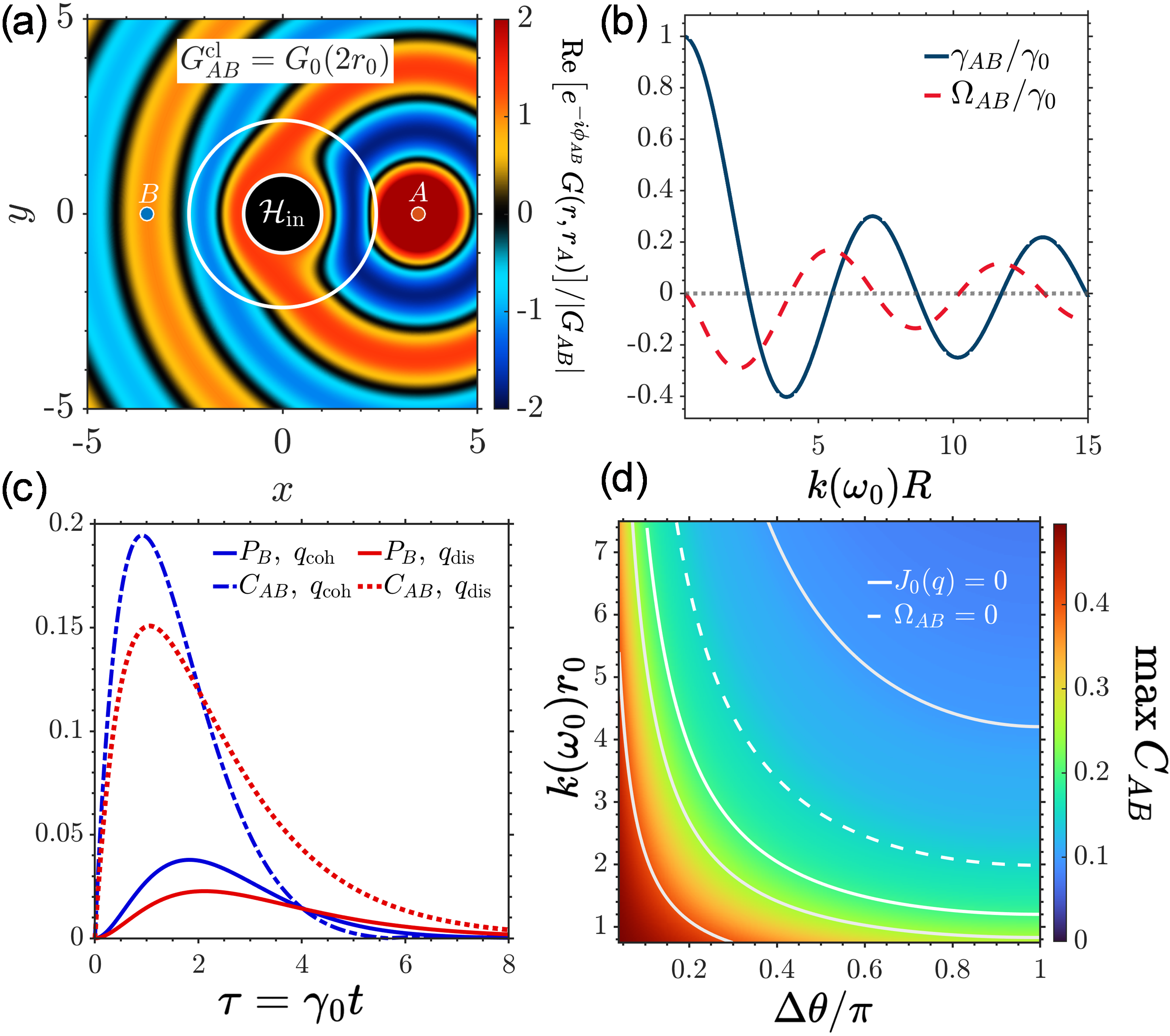}{\columnwidth}

\caption{\textbf{Shadowless exterior quantum communication.} (a) Phase-referenced Green field $\operatorname{Re}[e^{-i\phi_{AB}}G(\bm r,\bm r_A)]/|G_{AB}|$ generated by emitter $A$, with \revi{$G_{AB}=G(\bm r_B,\bm r_A)$ and} $\phi_{AB}=\arg G_{AB}$. The white circles delimit the isolated core and the transformed annulus. \revi{The emitters occupy antipodal positions at radius $r_0>b$. Their connecting chord crosses the core, but their cross response remains $G_{AB}^{\mathrm{cl}}=G_0(2r_0)$.} (b) Normalized \revi{cross-decay rate} $\gamma_{AB}/\gamma_0$ and coherent exchange $\Omega_{AB}/\gamma_0$ \revi{as functions of $q=k_0R_{AB}$, unchanged from their homogeneous-plate values. Here $\gamma_0$ is the individual flexural decay rate.} (c) Receiver population $P_B$ and concurrence $C_{AB}$ \revi{for the initial state $|e_Ag_B\rangle$, plotted against $\tau=\gamma_0t$,} at the first purely coherent cross-coupling point $q_{\mathrm{coh}}\simeq2.40483$ and the first purely dissipative point $q_{\mathrm{dis}}\simeq3.97585$. \revi{Individual emission persists at both points.} (d) Maximum generated concurrence $\max_\tau C_{AB}$ \revi{over time for the same initial state,} for equal-radius exterior emitters as a function of their angular separation and $k_0r_0$, with $q=2k_0r_0\sin(\Delta\theta/2)$. Solid and dashed curves identify the conditions $J_0(q)=0$ and $\Omega_{AB}=0$, respectively.}

\label{fig:shadowless_link}

\end{figure}

The distinct zeros of the two kernels allow geometry to select the character of the cross-coupling. At $q_{\mathrm{coh}}\simeq2.40483$, where $J_0(q_{\mathrm{coh}})=0$, \revi{the cross-decay rate} vanishes while coherent exchange remains. At $q_{\mathrm{dis}}\simeq3.97585$, where $Y_0(q_{\mathrm{dis}})+2K_0(q_{\mathrm{dis}})/\pi=0$, coherent exchange vanishes while \revi{cross decay} remains. Individual emission at rate $\gamma_0$ persists at both operating points. The ideal cloak therefore preserves a shadowless exterior link whose coherent and dissipative components can be selected through the emitter geometry alone, as summarized in Fig.~\ref{fig:shadowless_link}.

\paragraph{Collapse of reservoir distance.---}

Beyond the cloak, the identity map leaves the reservoir separation unchanged. Within the transformed annulus, however, the Green function samples separation in the virtual plate. Let us consider emitters placed on the circle $r_h=a+(b-a)\delta$, with $0<\delta<1$. The inverse transformation assigns this circle the virtual radius $\varrho_h=b\delta$. Two emitters separated by an angle $\Delta\theta$ therefore remain at the finite physical distance $2r_h\sin(|\Delta\theta|/2)$ apart, but the reservoir samples the virtual distance $d_{\mathrm v}=2\varrho_h\sin(|\Delta\theta|/2)$. As $\delta$ goes to zero, the physical radius approaches the finite value $a$, and the corresponding virtual circle contracts to a single point. 

\noindent \revi{In this limit,} the transformation makes spatially separated emitters collectively indistinguishable to the reservoir.

\revi{For the scalar displacement coupling used here, the Green function in the annulus is the homogeneous kernel evaluated at the virtual emitter positions. All emitters on the circle have the same local flexural decay rate $\gamma_h$, equal to $\gamma_0$ in the ideal model. Normalization by this rate gives}
\begin{equation}
\frac{\gamma_{jn}}{\gamma_h}
=
J_0\!\left[
2q_h\sin\!\left(\frac{|\theta_j-\theta_n|}{2}\right)
\right],
\qquad
q_h=k_0\varrho_h.
\label{eq:horizonkernel}
\end{equation}
For two antipodal emitters, the symmetric and antisymmetric single-excitation states have the near-boundary decay rates
\begin{equation}
\frac{\gamma_+}{\gamma_h}
=
2-q_h^2+O(q_h^4),
\qquad
\frac{\gamma_-}{\gamma_h}
=
q_h^2+O(q_h^4).
\label{eq:horizonBellrates}
\end{equation}
The symmetric state becomes superradiant, while the antisymmetric state becomes dark even though their physical separation approaches $2a$. 

\noindent The transformation therefore reaches the normalized Dicke limit without bringing the emitters together in the laboratory \cite{dicke1954}. Relative to the local lifetime $T_h=\gamma_h^{-1}$, the antisymmetric lifetime diverges as $T_-/T_h\simeq q_h^{-2}$. For $N$ emitters uniformly spaced at $\theta_j=2\pi j/N$, the radiative matrix in Eq.~\eqref{eq:horizonkernel} is circulant. Its eigenstates are the angular spin waves $|\ell\rangle=N^{-1/2}\sum_{j=0}^{N-1}e^{i\ell\theta_j}|e_j\rangle$, \revi{with $\ell=0,\ldots,N-1$,} where $|e_j\rangle$ denotes the single-excitation state localized at emitter $j$. The corresponding decay rates are
\begin{equation}
\Gamma_\ell
=
N\gamma_h\sum_{p\in\mathbb Z}J_{\ell+pN}^2(q_h)
\xrightarrow{q_h\to0}
\begin{cases}
N\gamma_h,&\ell=0,\\
0,&\ell\ne0.
\end{cases}
\label{eq:angularrates}
\end{equation}

In the limit $q_h\to0$, the normalized radiative coupling becomes rank one. \revi{The single collective operator then describes emission into the flexural reservoir} $L_h=\sqrt{\gamma_h}\sum_j\sigma_j^-$. \revi{This operator annihilates every single-excitation state} $|\psi_D\rangle=\sum_jd_j|e_j\rangle$ satisfying $\sum_jd_j=0$. \revi{These states form an $(N-1)$-dimensional radiatively dark subspace. For small but nonzero $q_h$,} these dark modes acquire radiative widths hierarchically as $\Gamma_\ell/(N\gamma_h)\propto q_h^{2\bar\ell}$, where $\bar\ell=\min_{p\in\mathbb Z}|\ell+pN|$. \revi{Modes with finer angular variation become dark more rapidly as the virtual radius shrinks. Absolute rates and reactive-level splittings in a material realization also depend on the probe coupling and the cloak regularization.}

\begin{figure}[t]

\centering

\letterfigure{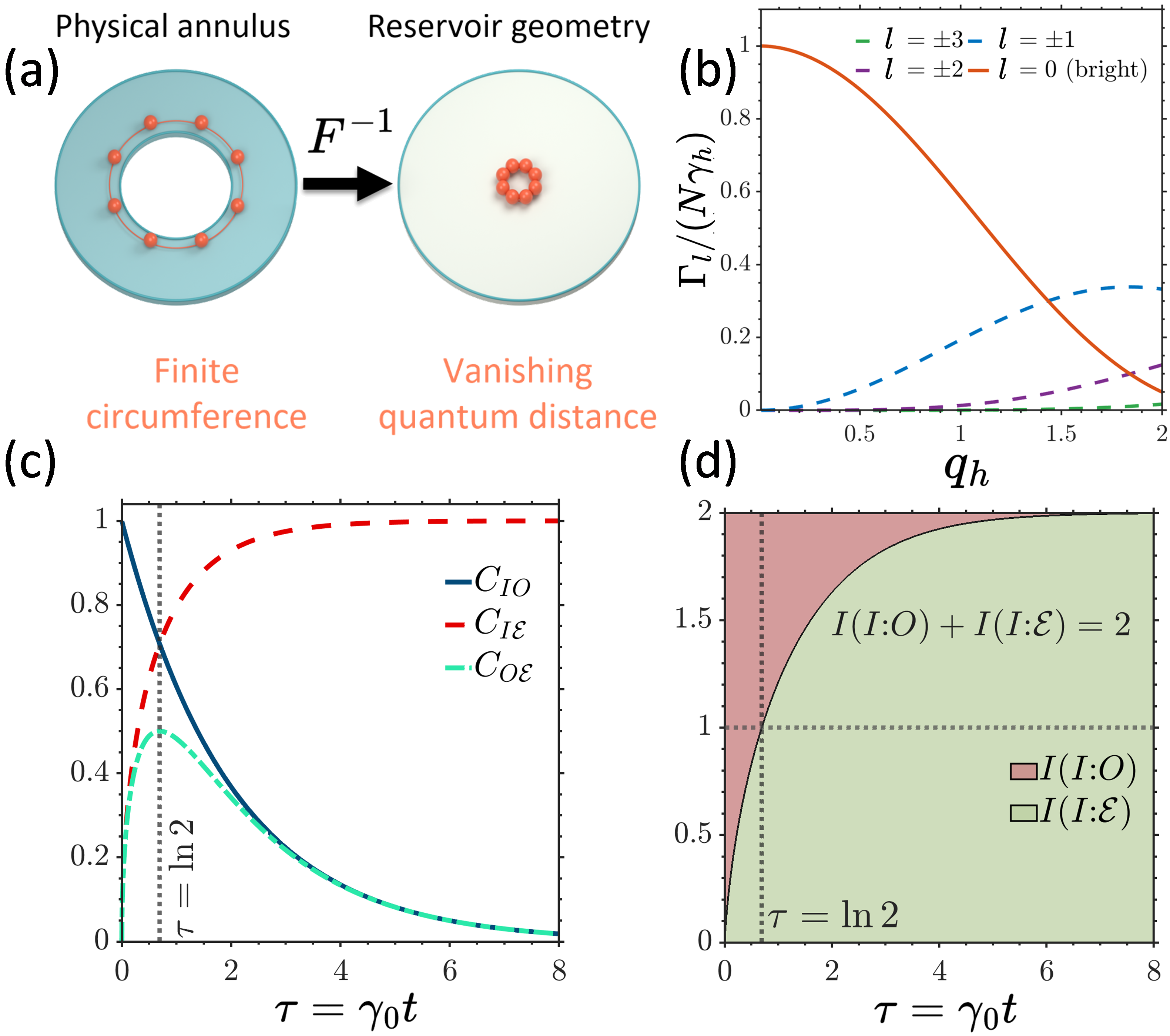}{\columnwidth}

\caption{\textbf{Reservoir-distance collapse and correlation flow.} (a) The inverse transformation maps an emitter ring \revi{at $r_h=a+(b-a)\delta$ to the virtual radius $\varrho_h=b\delta$. As $\delta\to0$, the physical circumference approaches $2\pi a$ and the virtual radius vanishes.} (b) Normalized radiative rates of the angular modes of an $N=8$ emitter ring versus $q_h=k_0\varrho_h$. \revi{Here $\gamma_h$ is the common individual flexural decay rate.} As $q_h\to0$, the symmetric mode approaches $\Gamma_0=N\gamma_h$, while the other $N-1$ single-excitation modes become dark. (c) In a separate cross-boundary Bell protocol, \revi{emitters $I$ and $O$ initially share $(|e_Ig_O\rangle+|g_Ie_O\rangle)/\sqrt2$, with the exterior reservoir $\mathcal E$ in its vacuum. The interior qubit remains long-lived as $O$ emits, transferring entanglement from the $IO$ pair to the $I\mathcal E$ pair.} (d) The corresponding mutual informations satisfy $I(I{:}O)+I(I{:}\mathcal E)=2$ bits and \revi{each equal one bit at $\tau=\gamma_0t=\ln2$, where $\gamma_0$ is the exterior emitter's decay rate.}}

\label{fig:boundary_physics}

\end{figure}

Figures~\ref{fig:boundary_physics}(a) and \ref{fig:boundary_physics}(b) show the collapse of virtual distance and the resulting bright--dark spectrum. \revi{For emitters initially entangled across the inner boundary, factorization excludes reservoir-mediated excitation exchange between the two sides. Their correlations can still evolve through the local dynamics of each part.}

\paragraph{Correlation and nonlocality flow.---}

Let us now consider an interior qubit $I$ at $r_I<a$ and an exterior qubit $O$ at $r_O>b$, initially prepared in the Bell state $(|e_Ig_O\rangle+|g_Ie_O\rangle)/\sqrt2$, with the exterior flexural reservoir $\mathcal E$ in its vacuum. We take this Bell pair as an initial resource, prepared before the isolation is established or through controls independent of the transformed flexural reservoir. The interior qubit is assumed to be long-lived on the protocol's timescale, so its evolution under the interior and other environmental channels is negligible. Green-operator factorization then prevents the exterior reservoir from driving $I$, while $O$ emits locally into a normalized one-phonon wave packet $|1_{\mathcal E}(\tau)\rangle$. After absorbing irrelevant local phases, the joint state is
\begin{equation}
\begin{aligned}
|\Psi(\tau)\rangle=\frac1{\sqrt2}\Bigl[&
|e_Ig_O,0_{\mathcal E}\rangle\\
&+|g_I\rangle\bigl(
c|e_O,0_{\mathcal E}\rangle
+s|g_O,1_{\mathcal E}(\tau)\rangle
\bigr)\Bigr],
\end{aligned}
\label{eq:Wstate}
\end{equation}
where $c=e^{-\tau/2}$ and $s=\sqrt{1-e^{-\tau}}$, \revi{with $\tau=\gamma_0t$. At each time, the reservoir state has support only on the vacuum and the emitted one-phonon packet, so $\mathcal E$ acts as an effective qubit.} The pairwise concurrences are
\begin{equation}
C_{IO}=c,\quad
C_{I\mathcal E}=s,\quad
C_{O\mathcal E}=cs,
\quad
C_{IO}^2+C_{I\mathcal E}^2=1.
\label{eq:concurrences}
\end{equation}
\indent \revi{As the excitation leaves $O$, the entanglement initially shared by the two emitters is transferred continuously to the outgoing packet. This transfer follows from the coherent local evolution of $O$ and $\mathcal E$ and requires no measurement or postselection. As $\tau\to\infty$, the exterior emitter factors out in its ground state, leaving a maximally entangled interior--radiation pair. The reduced state of $I$ remains maximally mixed throughout the emission.} \revi{The redistribution of total correlations can be quantified by mutual information.} Let $I(X{:}Y)=S_X+S_Y-S_{XY}$, with $S_X=-\operatorname{Tr}(\rho_X\log_2\rho_X)$, and define the binary entropy $h_2(x)=-x\log_2x-(1-x)\log_2(1-x)$. Reduction of Eq.~\eqref{eq:Wstate} gives
\begin{equation}
\begin{aligned}
I(I{:}O)&=1+h_2(c^2/2)-h_2(s^2/2),\\
I(I{:}\mathcal E)&=1+h_2(s^2/2)-h_2(c^2/2),\\
I(I{:}O)+I(I{:}\mathcal E)&=2\ \mathrm{bits}.
\end{aligned}
\label{eq:MIsum}
\end{equation}
\revi{The constant sum follows from global purity, which gives $S_{IO}=S_{\mathcal E}$ and $S_{I\mathcal E}=S_O$, and the fixed entropy $S_I=1$.} At $\tau_\times=\ln2$, \revi{half of the excitation initially carried by $O$ has been emitted}, $c^2=s^2=1/2$, and both mutual informations equal one bit. Figures~\ref{fig:boundary_physics}(c) and \ref{fig:boundary_physics}(d) show this continuous redistribution from matter to radiation. \revi{The same time also separates the intervals of Bell-inequality violation for the two pairs. 

\noindent Testing the interior--radiation pair requires coherent, mode-selective measurements in the vacuum--one-phonon subspace} $\{|0_{\mathcal E}\rangle,|1_{\mathcal E}\rangle\}$ of the outgoing packet. Let $\mathcal B_{XY}^{\max}$ denote the \revi{Clauser--Horne--Shimony--Holt (CHSH)} parameter optimized over local \revi{Pauli} measurements on $X$ and $Y$, with local bound $2$ \cite{clauser1969,horodecki1995}. For the two reduced pairs,
\begin{equation}
\mathcal B_{IO}^{\max}=2\sqrt2\,c,
\qquad
\mathcal B_{I\mathcal E}^{\max}=2\sqrt2\,s,
\label{eq:CHSHflow}
\end{equation}
\revi{which satisfy} $\left(\mathcal B_{IO}^{\max}\right)^2+\left(\mathcal B_{I\mathcal E}^{\max}\right)^2=8$. The emitter pair violates the CHSH inequality for $\tau<\tau_\times$, whereas the interior--radiation pair violates it for $\tau>\tau_\times$; at the crossing, both parameters reach the local bound. \revi{Both optima can be attained with $\sigma_x$ and $\sigma_y$ as the shared measurements on $I$.} Equation~\eqref{eq:CHSHflow} saturates the CHSH monogamy relation \cite{toner2006}. The Bell-nonlocal partner of the isolated qubit therefore changes from matter to radiation through the local $O$--$\mathcal E$ interaction. The protocol separates the redistribution of correlations already shared across the boundary from flexural-bath-mediated signaling through it.

\paragraph{Discussion.---}

\revi{We have constructed an ideal flexural reservoir in which a specified decoupled interface realization isolates the core without changing interactions between exterior emitters. The collective response near the inner boundary shows why physical separation alone does not determine collective emission. Emitters at finite distances from one another approach a common emission channel as their virtual separation vanishes.} \revi{The dynamical isolation also allows correlations initially shared across the boundary to evolve through local processes. \revi{For a long-lived interior qubit, exterior emission transfers the entanglement initially shared by the two emitters to the interior--radiation pair, without acting on the hidden qubit.} The information-horizon analogy concerns this redistribution of pre-existing correlations. The radiation inherits entanglement supplied by the initial Bell pair; the protocol does not recover a quantum state initially confined to the core.}  \revi{These conclusions concern the ideal transformed flexural channel, with the explicit emission dynamics evaluated in the vacuum weak-coupling Markovian regime. \revi{Other environmental channels require independent control, including electromagnetic couplings that can reshape fluorescence spectra and emission dynamics in the strong-coupling regime \cite{hatifi2022}.} For a finite, regularized cloak, the remaining questions concern the residual coupling across the inner boundary and the changes in exterior interactions. The near-boundary collective spectrum must also be evaluated to determine how regularization limits the subradiant lifetimes.}

\paragraph{Acknowledgments.---} This work was supported by the EU through the EIC Pathfinder Challenges 2022 call through the Research Grant 101115149 (project ARTEMIS).

\bibliographystyle{apsrev4-2}
\input{Manuscript.bbl}

\clearpage
\onecolumngrid
\setcounter{secnumdepth}{1}
\setcounter{secnumdepth}{2} 

\appendix

\section*{Supplemental Material for "Quantum Geometry of a Cloak"}
This Supplemental Material gives the complete technical specification and derivations underlying the Letter. We first derive and quantize the homogeneous Kirchhoff--Love reservoir and state precisely the Green-function parametrization used for the emitter dynamics. We then define the ideal transformed reservoir as a unitary push-forward, specify its measure and operator domain, and identify the decoupled finite-energy radiative realization for which the Green operator factorizes. This construction yields the vanishing interior--exterior blocks and the exact preservation of matrix elements between points beyond the cloak. We subsequently derive the exterior two-emitter dynamics, the normalized Green kernel inside the annulus, the collapse of reservoir distance, the collective angular-mode spectrum, and \revi{the redistribution of correlations between the exterior emitter and its outgoing radiation, characterized through concurrence, mutual information, and Bell nonlocality}. \revi{We finally examine the effects of finite interior lifetime and incomplete collection.}

\section{Homogeneous flexural reservoir}

\label{sec:S_homogeneous}

\subsection{Kirchhoff--Love operator and dispersion}

\noindent \revi{We consider an infinite, homogeneous, isotropic Kirchhoff--Love plate with bending stiffness $D>0$ and areal mass density $\mu>0$. With time dependence $e^{-i\omega t}$, the complex transverse displacement amplitude $u(\bm r;\omega)$ under a transverse force per unit area $f(\bm r;\omega)$ satisfies}

\begin{equation}
 \mathcal L_0(\omega)u
 \equiv\left(D\nabla^4-\mu\omega^2\right)u=f.
 \label{eq:S_KL}
\end{equation}
\revi{For free propagation, $f=0$. Substituting a plane wave $u_{\bm k}(\bm r)\propto e^{i\bm k\cdot\bm r}$, with $k=|\bm k|$, into Eq.~\eqref{eq:S_KL} gives}

\begin{equation}
 Dk^4-\mu\omega^2=0,
 \qquad
 \omega_{\bm k}=\alpha k^2,
 \qquad
 \alpha=\sqrt{\frac{D}{\mu}}.
 \label{eq:S_dispersion}
\end{equation}
At a fixed positive frequency,

\begin{equation}
 k(\omega)=\left(\frac{\mu\omega^2}{D}\right)^{1/4}>0.
 \label{eq:S_wavenumber}
\end{equation}

\subsection{Fourier derivation of the retarded Green function}

\noindent \revi{For positive frequency $\omega$, the retarded Green function gives the displacement per unit point force and satisfies}

\begin{equation}
 \left(D\nabla^4-\mu(\omega+i0^+)^2\right)
 G_0(\bm r-\bm r';\omega)
 =\delta^{(2)}(\bm r-\bm r').
 \label{eq:S_G_definition}
\end{equation}
Here \(\delta^{(2)}\) is the Dirac distribution with respect to Euclidean area, normalized by \(\int_{\mathbb R^2}\delta^{(2)}(\bm r-\bm r')f(\bm r')\,d^2r'=f(\bm r)\). \revi{The prescription $\omega\to\omega+i0^+$ denotes the limit from the upper half of the complex-frequency plane and selects the causal response for the adopted $e^{-i\omega t}$ convention.} We use the Fourier convention

\begin{align}
 G_0(\bm R;\omega)
 &=\int_{\mathbb R^2}\frac{d^2p}{(2\pi)^2}\,
 e^{i\bm p\cdot\bm R}\,
 \widetilde G_0(\bm p;\omega),
 \label{eq:S_Fourier_forward}\\
 \widetilde G_0(\bm p;\omega)
 &=\int_{\mathbb R^2}d^2R\,
 e^{-i\bm p\cdot\bm R}G_0(\bm R;\omega),
 \label{eq:S_Fourier_inverse}
\end{align}
where $\bm R=\bm r-\bm r'$ and \(p=|\bm p|\). Equation~\eqref{eq:S_G_definition} yields

\begin{equation}
 \widetilde G_0(\bm p;\omega)
 =\frac{1}{D\left[p^4-k(\omega)^4-i0^+\right]}.
 \label{eq:S_G_momentum}
\end{equation}
\revi{Writing $k=k(\omega)$, the fourth-order denominator factorizes in the retarded boundary-value limit as}

\begin{equation}
 \frac{1}{p^4-k^4-i0^+}
 =\frac{1}{2k^2}
 \left[
 \frac{1}{p^2-k^2-i0^+}
 -\frac{1}{p^2+k^2}
 \right].
 \label{eq:S_partial_fraction}
\end{equation}
The two-dimensional outgoing Helmholtz and modified-Helmholtz transforms are

\begin{align}
 \int_{\mathbb R^2}\frac{d^2p}{(2\pi)^2}
 \frac{e^{i\bm p\cdot\bm R}}{p^2-k^2-i0^+}
 &=\frac{i}{4}H_0^{(1)}(kR),
 \label{eq:S_Helmholtz_transform}\\
 \int_{\mathbb R^2}\frac{d^2p}{(2\pi)^2}
 \frac{e^{i\bm p\cdot\bm R}}{p^2+k^2}
 &=\frac{1}{2\pi}K_0(kR)
 =\frac{i}{4}H_0^{(1)}(ikR),
 \label{eq:S_modified_transform}
\end{align}
with $R=|\bm R|$. \revi{Here $H_0^{(1)}$ is the Hankel function of the first kind and order zero, and $K_0$ is the modified Bessel function of the second kind and order zero.} Substitution into Eq.~\eqref{eq:S_partial_fraction} gives

\begin{equation}
 G_0(R;\omega)=\frac{i}{8Dk(\omega)^2}
 \left[
 H_0^{(1)}(k(\omega)R)
 -H_0^{(1)}(ik(\omega)R)
 \right].
 \label{eq:S_G_closed}
\end{equation}
The first term is the outgoing propagating branch; the second term is exponentially localized and follows from the additional factor $p^2+k^2$ of the fourth-order operator. For real $q>0$,

\begin{equation}
 H_0^{(1)}(q)=J_0(q)+iY_0(q),
 \qquad
 H_0^{(1)}(iq)=\frac{2}{\pi i}K_0(q).
 \label{eq:S_Bessel_identities}
\end{equation}
Here \(J_0\) and \(Y_0\) are Bessel functions of the first and second kinds and order zero. Equation~\eqref{eq:S_G_closed} therefore separates into

\begin{align}
 \operatorname{Im}G_0(R;\omega)
 &=\frac{J_0(kR)}{8Dk^2},
 \label{eq:S_ImG}\\
 \operatorname{Re}G_0(R;\omega)
 &=-\frac{1}{8Dk^2}
 \left[
 Y_0(kR)+\frac{2}{\pi}K_0(kR)
 \right].
 \label{eq:S_ReG}
\end{align}
\revi{The $K_0$ contribution is real and therefore enters only the reactive response. The radiative response comes from the propagating pole at $p=k$.}

\subsection{Dimensional and limiting checks}

\noindent \revi{The bending stiffness $D$ has units of force times length. The prefactor $1/(Dk^2)$ in Eq.~\eqref{eq:S_G_closed} therefore has units of displacement per force, as required for a point-force Green function.} At large separation, $K_0(kR)$ decays exponentially, whereas $H_0^{(1)}(kR)$ decays algebraically as $(kR)^{-1/2}$. \revi{The leading far-field response is therefore propagating.} At small separation, the logarithmic terms cancel:

\begin{equation}
 Y_0(q)+\frac{2}{\pi}K_0(q)=\mathcal O(q^2\ln q),
 \qquad q\to0^+.
 \label{eq:S_small_reactive_cancel}
\end{equation}
Consequently, the scalar displacement Green function has a finite coincidence limit

\begin{equation}
 G_0(0;\omega)=\frac{i}{8Dk(\omega)^2}.
 \label{eq:S_G_coincident}
\end{equation}
\revi{At fixed positive frequency, this ideal displacement model therefore has a finite local radiative response and a vanishing local reactive part. Probes coupled to spatial derivatives of displacement} can reintroduce short-distance singularities, in which case their local shift requires a microscopic cutoff and renormalization.

\section{Quantization and Green-function master equation}

\label{sec:S_quantization}

\subsection{Mode normalization}
\noindent To fix the normalization, we first place the homogeneous plate in the periodic square
\begin{equation}
 \mathcal Q_L=[-L/2,L/2)\times[-L/2,L/2),
 \qquad
 \mathcal S=L^2,
 \label{eq:S_quantization_box}
\end{equation}
where \(\mathcal S\) is the quantization area. When the cloak is present, we take \(L>2b\), so the radial map is already the identity at the box boundary. The allowed wavevectors and frequencies are
\begin{equation}
 \bm k=\frac{2\pi}{L}(n_x,n_y),
 \qquad
 (n_x,n_y)\in\mathbb Z^2,
 \qquad
 \omega_{\bm k}=\alpha|\bm k|^2.
 \label{eq:S_allowed_k}
\end{equation}
The rigid translation \(\bm k=\bm0\) has zero frequency and is separated from the flexural oscillator reservoir. Equivalently, the mode expansion acts on the zero-mean displacement subspace of \(\mathcal Q_L\). In the interaction picture,
\begin{equation}
 \hat u(\bm r,t)
 =\hat u^{(+)}(\bm r,t)+\hat u^{(-)}(\bm r,t),
 \label{eq:S_field_split}
\end{equation}
with
\begin{align}
 \hat u^{(+)}(\bm r,t)
 &=\sum_{\bm k\ne\bm0}
 \sqrt{\frac{\hbar}{2\mu\mathcal S\omega_{\bm k}}}\,
 e^{i\bm k\cdot\bm r-i\omega_{\bm k}t}\hat a_{\bm k},
 \label{eq:S_field_positive}\\
 \hat u^{(-)}(\bm r,t)
 &=\left[\hat u^{(+)}(\bm r,t)\right]^\dagger,
 \label{eq:S_field_negative}\\
 [\hat a_{\bm k},\hat a_{\bm k'}^\dagger]
 &=\delta_{\bm k,\bm k'},
 \qquad
 [\hat a_{\bm k},\hat a_{\bm k'}]=0.
 \label{eq:S_commutator}
\end{align}
Here \(\hat a_{\bm k}\) annihilates one flexural quantum in mode \(\bm k\), \(\delta_{\bm k,\bm k'}\) is the Kronecker delta, and the reservoir vacuum is defined by \(\hat a_{\bm k}|0_{\mathcal E}\rangle=0\) for every \(\bm k\ne\bm0\). We denote this oscillator reservoir by \(\mathcal E\). With the momentum density \(\hat\pi(\bm r,t)=\mu\,\partial_t\hat u(\bm r,t)\), this normalization gives
\begin{equation}
 [\hat u(\bm r,t),\hat\pi(\bm r',t)]
 =i\hbar\,\delta_{L,\perp}^{(2)}(\bm r-\bm r'),
 \qquad
 \delta_{L,\perp}^{(2)}(\bm R)
 =\frac{1}{\mathcal S}\sum_{\bm k\ne\bm0}e^{i\bm k\cdot\bm R},
 \label{eq:S_canonical_commutator}
\end{equation}
where \(\delta_{L,\perp}^{(2)}\) is the periodic delta distribution projected onto zero-mean functions. After subtracting the state-independent vacuum energy, the free reservoir Hamiltonian is
\begin{equation}
 H_{\mathcal E}
 =\sum_{\bm k\ne\bm0}\hbar\omega_{\bm k}
 \hat a_{\bm k}^\dagger\hat a_{\bm k}.
 \label{eq:S_bath_H}
\end{equation}
The infinite-plate limit is \(L\to\infty\), in which
\begin{equation}
 \frac{1}{\mathcal S}\sum_{\bm k}
 \longrightarrow
 \int_{\mathbb R^2}\frac{d^2k}{(2\pi)^2}.
 \label{eq:S_thermodynamic_limit}
\end{equation}
\revi{Omitting the single zero mode does not change the infinite-plate Green function at fixed positive frequency.} The point field in Eq.~\eqref{eq:S_field_positive} is an operator-valued distribution. A physical transducer samples a real profile \(f_j(\bm r)\), normalized by \(\int_{\mathbb R^2}f_j(\bm r)\,d^2r=1\), and couples to the smeared coordinate
\begin{equation}
 \hat u[f_j]
 =\int_{\mathbb R^2}d^2r\,
 f_j(\bm r-\bm r_j)\hat u(\bm r).
 \label{eq:S_smeared_field}
\end{equation}
\revi{The point-probe approximation applies when the spatial extent of $f_j$ is small compared with $k_0^{-1}$ and with every inter-emitter separation.} Ultraviolet-sensitive local shifts depend on the profile and are absorbed into the renormalized transition frequency; all nonzero-separation kernels used in the Letter are finite in the point limit.

The finite box in Eq.~\eqref{eq:S_quantization_box} is also retained as an infrared regulator during the microscopic weak-coupling reduction. Removing the single rigid mode does not remove the logarithmic low-frequency vacuum fluctuation of absolute displacement, since a normalized profile has $\widetilde f_j(\bm0)=1$ and $\langle\hat u[f_j]^2\rangle$ contains an integral proportional to $\int_{2\pi/L}dk/k$. Spatial smearing regularizes the ultraviolet \revi{vacuum fluctuations} but does not remove this infrared contribution. The infinite-plate kernels below specify the renormalized finite-frequency second-order generator, after local transition-frequency shifts have been absorbed into $\omega_0$. A microscopic implementation must retain a low-frequency cutoff for which the weak-coupling and Markov approximations remain valid.

\subsection{Scalar emitter coupling}

\noindent For identical two-level probes,
\begin{equation}
 H_{\mathrm q}
 =\hbar\omega_0\sum_j\sigma_j^+\sigma_j^-.
 \label{eq:S_qubit_H}
\end{equation}
The ladder operators are \(\sigma_j^+=|e_j\rangle\langle g_j|\) and \(\sigma_j^-=|g_j\rangle\langle e_j|\), where \(|g_j\rangle\) and \(|e_j\rangle\) are the ground and excited states of probe \(j\). \revi{The probes couple linearly to the local displacement through}
\begin{equation}
 H_{\mathrm{lin}}
 =\hbar\lambda\sum_j
 (\sigma_j^++\sigma_j^-)\hat u(\bm r_j).
 \label{eq:S_full_interaction}
\end{equation}
Here \(\lambda\) \revi{is real and} has dimensions of \revi{angular} frequency per displacement. \revi{The resonant part is}
\begin{equation}
 H_{\mathrm{int}}
 =\hbar\lambda\sum_j
 \left[
 \sigma_j^+\hat u^{(+)}(\bm r_j)
 +\sigma_j^-\hat u^{(-)}(\bm r_j)
 \right].
 \label{eq:S_interaction}
\end{equation}
\revi{This is} the interaction displayed in the Letter. With the convention of Eq.~\eqref{eq:S_field_positive}, \(\sigma_j^+\hat u^{(+)}\) absorbs a reservoir quantum and \(\sigma_j^-\hat u^{(-)}\) emits one. \revi{Equation~\eqref{eq:S_interaction} gives the resonant decay kernel at second order in $\lambda$. Obtaining the reactive kernel proportional to $\operatorname{Re}G$ additionally requires retaining the virtual terms of Eq.~\eqref{eq:S_full_interaction} before the final secular approximation. Discarding those terms at the Hamiltonian level omits part of the dispersive principal-value contribution.}

\subsection{Born--Markov reduction}
\noindent In the interaction picture and to second order in $\lambda$, the reduced density operator obeys
\begin{equation}
\frac{d\rho}{dt}
=-\frac{1}{\hbar^2}\int_0^\infty ds\,
\operatorname{Tr}_{\mathcal E}
\left[
H_{\mathrm{lin}}(t),
\left[
H_{\mathrm{lin}}(t-s),
\rho(t)\otimes|0_{\mathcal E}\rangle\langle0_{\mathcal E}|
\right]
\right].
\label{eq:S_BM_start}
\end{equation}
The vacuum correlation function entering Eq.~\eqref{eq:S_BM_start} is
\begin{equation}
 \mathcal C_{jn}(s)
 =\langle0_{\mathcal E}|
 \hat u^{(+)}(\bm r_j,s)
 \hat u^{(-)}(\bm r_n,0)
 |0_{\mathcal E}\rangle.
 \label{eq:S_correlation_function}
\end{equation}
Substitution of Eq.~\eqref{eq:S_field_positive} gives
\begin{equation}
 \mathcal C_{jn}(s)
 =\sum_{\bm k\ne\bm0}
 \frac{\hbar}{2\mu\mathcal S\omega_{\bm k}}\,
 e^{i\bm k\cdot(\bm r_j-\bm r_n)}
 e^{-i\omega_{\bm k}s}.
 \label{eq:S_correlation_modes}
\end{equation}
To relate the vacuum correlation to the retarded Green function, we first Fourier transform Eq.~\eqref{eq:S_correlation_modes}. Writing $\bm R=\bm r_j-\bm r_n$ gives
\begin{align*}
 \int_{-\infty}^{\infty}ds\,
 e^{i\omega s}\mathcal C_{jn}(s)
 &=
 \sum_{\bm k\ne\bm0}
 \frac{\hbar\,e^{i\bm k\cdot\bm R}}
 {2\mu\mathcal S\omega_{\bm k}}
 \int_{-\infty}^{\infty}ds\,
 e^{i(\omega-\omega_{\bm k})s}\\
 &=
 \frac{\pi\hbar}{\mu\mathcal S}
 \sum_{\bm k\ne\bm0}
 \frac{e^{i\bm k\cdot\bm R}}{\omega_{\bm k}}
 \delta(\omega-\omega_{\bm k}).
\end{align*}
The time integral is $2\pi\delta(\omega-\omega_{\bm k})$, so the Fourier transform selects reservoir modes at the observation frequency. The retarded Green function of the same finite-box reservoir has the spectral representation
\begin{equation}
 G_0(\bm r_j,\bm r_n;\omega)
 =\frac{1}{\mu\mathcal S}
 \sum_{\bm k\ne\bm0}
 \frac{e^{i\bm k\cdot\bm R}}
 {\omega_{\bm k}^2-(\omega+i0^+)^2}.
 \label{eq:S_G_mode_spectral}
\end{equation}
At finite $L$, this is the periodic Green function restricted to zero-mean displacements. To extract its imaginary part, we separate the positive- and negative-frequency poles:
\begin{equation*}
 \frac{1}{\omega_{\bm k}^2-(\omega+i0^+)^2}
 =
 \frac{1}{2\omega_{\bm k}}
 \left[
 \frac{1}{\omega_{\bm k}-\omega-i0^+}
 +
 \frac{1}{\omega_{\bm k}+\omega+i0^+}
 \right].
\end{equation*}
Using
\begin{equation*}
 \frac{1}{x\pm i0^+}
 =\mathcal P\frac{1}{x}\mp i\pi\delta(x),
\end{equation*}
where $\mathcal P$ denotes the Cauchy principal value, gives
\begin{equation*}
 \operatorname{Im}
 \frac{1}{\omega_{\bm k}^2-(\omega+i0^+)^2}
 =
 \frac{\pi}{2\omega_{\bm k}}
 \left[
 \delta(\omega-\omega_{\bm k})
 -
 \delta(\omega+\omega_{\bm k})
 \right].
\end{equation*}
For $\omega>0$, the second delta function has no support because $\omega_{\bm k}>0$. Moreover, the mode sum contains both $\bm k$ and $-\bm k$ with the same frequency. Their sine terms cancel, allowing the spatial phase to be replaced by $\cos(\bm k\cdot\bm R)$ before taking the imaginary part. Consequently,
\begin{align*}
 \operatorname{Im}G_0(\bm r_j,\bm r_n;\omega)
 &=
 \frac{\pi}{2\mu\mathcal S}
 \sum_{\bm k\ne\bm0}
 \frac{\cos(\bm k\cdot\bm R)}{\omega_{\bm k}}
 \delta(\omega-\omega_{\bm k})\\
 &=
 \frac{\pi}{2\mu\mathcal S}
 \sum_{\bm k\ne\bm0}
 \frac{e^{i\bm k\cdot\bm R}}{\omega_{\bm k}}
 \delta(\omega-\omega_{\bm k}),
 \qquad \omega>0.
\end{align*}
Comparison with the Fourier transform of $\mathcal C_{jn}$ therefore yields
\begin{equation}
 \int_{-\infty}^{\infty}ds\,
 e^{i\omega s}\mathcal C_{jn}(s)
 =
 2\hbar\,\operatorname{Im}
 G_0(\bm r_j,\bm r_n;\omega),
 \qquad \omega>0.
 \label{eq:S_FDT}
\end{equation}
In the continuum limit, the spectral representation in Eq.~\eqref{eq:S_G_mode_spectral} recovers the Fourier representation with kernel Eq.~\eqref{eq:S_G_momentum}. \revi{The decay and reactive coupling follow from the corresponding one-sided transform,}
\begin{equation}
 \int_0^\infty ds\,e^{i(\omega_0-\omega_{\bm k})s}
 =\pi\delta(\omega_0-\omega_{\bm k})
 +i\,\mathcal P\frac{1}{\omega_0-\omega_{\bm k}}.
 \label{eq:S_one_sided_identity}
\end{equation}
\revi{The delta-function term selects emission into modes resonant with the probes. Using Eq.~\eqref{eq:S_FDT}, the resulting decay matrix is}
\begin{equation*}
 \revi{
 \gamma_{jn}
 =\lambda^2\int_{-\infty}^{\infty}ds\,
 e^{i\omega_0s}\mathcal C_{jn}(s)
 =2\hbar\lambda^2
 \operatorname{Im}G_0(\bm r_j,\bm r_n;\omega_0).
 }
\end{equation*}
\revi{For distinct probes, the principal-value terms generate coherent exchange between $|e_jg_n,0_{\mathcal E}\rangle$ and $|g_je_n,0_{\mathcal E}\rangle$. Two intermediate states contribute. Emission by the excited probe produces $|g_jg_n,1_{\bm k}\rangle$, with energy denominator $\hbar(\omega_0-\omega_{\bm k})$. The counter-rotating process instead produces $|e_je_n,1_{\bm k}\rangle$, with denominator $-\hbar(\omega_0+\omega_{\bm k})$. Using the same $\bm k\leftrightarrow-\bm k$ symmetry as above, both contributions can be written with the same spatial phase. With the exchange sign convention of the Letter,}
\begin{equation*}
\begin{aligned}
-\Omega_{jn}
&=\frac{\hbar\lambda^2}{2\mu\mathcal S}\,
\mathcal P\sum_{\bm k\ne\bm0}
\frac{e^{i\bm k\cdot(\bm r_j-\bm r_n)}}{\omega_{\bm k}}
\left[
\frac{1}{\omega_0-\omega_{\bm k}}
-\frac{1}{\omega_0+\omega_{\bm k}}
\right]\\
&=\revi{
\frac{\hbar\lambda^2}{\mu\mathcal S}\,
\mathcal P\sum_{\bm k\ne\bm0}
\frac{e^{i\bm k\cdot(\bm r_j-\bm r_n)}}
{\omega_0^2-\omega_{\bm k}^2}
}\\
&=-\hbar\lambda^2\operatorname{Re}G_0(\bm r_j,\bm r_n;\omega_0).
\end{aligned}
\end{equation*}
\revi{The last equality follows by taking the real part of Eq.~\eqref{eq:S_G_mode_spectral}.} The corresponding transformed result follows by pushing forward the mode functions. We define the \revi{response kernel at the transition frequency} by

\begin{equation}
\Sigma_{jn}(\omega_0)
=\mathcal A\,G(\bm r_j,\bm r_n;\omega_0),
\qquad \mathcal A=\hbar\lambda^2>0 \, \text{ which follows from the field normalization in Eq.~\eqref{eq:S_field_positive}}.
\label{eq:S_self_energy}
\end{equation}
For $j\ne n$, the retarded \revi{self-energy in angular-frequency units} is $-\Sigma_{jn}=-\Omega_{jn}-i\gamma_{jn}/2$. Local transition-frequency shifts are absorbed into the physical $\omega_0$. A field normalization may also absorb a constant into \(\mathcal A\); we therefore retain \(\mathcal A\) explicitly in the Letter. \revi{These operations preserve the absence of cross-boundary couplings when each probe samples only its own surroundings. 
\newpage
\noindent After averaging out terms oscillating at $2\omega_0$ and returning to the Schrödinger picture, the master equation and effective Hamiltonian are}
\begin{align}
 \dot\rho
 &=-\frac{i}{\hbar}[H_{\mathrm{eff}},\rho]
 +\frac12\sum_{j,n}\gamma_{jn}
 \left(
 2\sigma_n^-\rho\sigma_j^+
 -\{\sigma_j^+\sigma_n^-,\rho\}
 \right),
 \label{eq:S_master}\\
 \frac{H_{\mathrm{eff}}}{\hbar}
 &=\omega_0\sum_j\sigma_j^+\sigma_j^-
 -\sum_{j\ne n}\Omega_{jn}\sigma_j^+\sigma_n^-,
 \label{eq:S_Heff}\\
 \gamma_{jn}
 &=2\mathcal A\operatorname{Im}
 G(\bm r_j,\bm r_n;\omega_0),
 \label{eq:S_gamma_G}\\
 \Omega_{jn}
 &=\mathcal A\operatorname{Re}
 G(\bm r_j,\bm r_n;\omega_0),
 \qquad \revi{j\ne n}.
 \label{eq:S_Omega_G}
\end{align}
The braces in Eq.~\eqref{eq:S_master} denote the anticommutator, \(\{A,B\}=AB+BA\). \revi{The decay matrix is positive semidefinite because its spectral representation is a sum of nonnegative mode contributions.} For arbitrary complex coefficients \(v_j\),

\begin{equation}
 \sum_{j,n}v_j^*\gamma_{jn}v_n
 =2\pi\lambda^2
 \sum_{\bm k\ne\bm0}
 \frac{\hbar}{2\mu\mathcal S\omega_{\bm k}}
 \left|\sum_jv_je^{-i\bm k\cdot\bm r_j}\right|^2
 \delta(\omega_0-\omega_{\bm k})
 \ge0.
 \label{eq:S_decay_positive}
\end{equation}
\revi{This ensures complete positivity of the secular master equation.}

\section{Ideal transformation and Green-operator factorization}

\label{sec:S_factorization}

\subsection{Radial map, inverse map, and Jacobian}

\noindent Let $\bm X=(\varrho,\Theta)$ denote polar coordinates in the virtual homogeneous plate and $\bm x=(r,\theta)$ coordinates in the physical plate. The ideal radial transformation is

\begin{equation}
 (r,\theta)=F(\varrho,\Theta)=
 \begin{cases}
 \left(a+\beta\varrho,\Theta\right),&0<\varrho<b,\\
 (\varrho,\Theta),&\varrho\ge b,
 \end{cases}
 \qquad
 \beta=\frac{b-a}{b}.
 \label{eq:S_map}
\end{equation}
\revi{Here $0<a<b$ are the inner and outer cloak radii. The map sends the punctured virtual disk $0<\varrho<b$ onto the physical annulus $a<r<b$ and leaves the homogeneous exterior unchanged.} Within the annulus $a<r<b$, its inverse is

\begin{equation}
 \varrho=F^{-1}_r(r)=\frac{r-a}{\beta}
 =\frac{b(r-a)}{b-a},
 \qquad
 \Theta=\theta.
 \label{eq:S_inverse_map}
\end{equation}
The virtual area element is $d^2X=\varrho\,d\varrho\,d\Theta$, whereas the physical Euclidean area element is $d^2x=r\,dr\,d\theta$. Their ratio is

\begin{equation}
 J_F(\varrho)
 =\frac{d^2x}{d^2X}
 =\frac{r\,dr}{\varrho\,d\varrho}
 =\frac{\beta r}{\varrho}
 =\frac{\beta^2r}{r-a}
 \quad (a<r<b).
 \label{eq:S_Jacobian}
\end{equation}
The Jacobian diverges as $r\to a^+$, expressing the singular expansion of the virtual origin into the physical inner circle. The map is continuous at \(r=b\), but its radial derivative changes from \(\beta\) on the inner side to unity on the outer side. \revi{The matching conditions at this interface follow from the pushed-forward operator domain. For a smooth virtual field $\psi$, the physical field is $u=U_F\psi=\psi\circ F^{-1}$. Continuity of $\psi$ and its radial derivative at $\varrho=b$ therefore gives}

\begin{equation}
 u(b^-,\theta)=u(b^+,\theta),
 \qquad
 \beta\,\partial_ru(b^-,\theta)=\partial_ru(b^+,\theta).
 \label{eq:S_outer_kinematic_conditions}
\end{equation}
\revi{The factor $\beta$ in the slope relation follows from $\partial_\varrho\psi=\beta\,\partial_ru$ on the annular side. The corresponding transformed bending-moment and shear conditions follow from the weak formulation in Eq.~\eqref{eq:S_formout}.}

\subsection{\revi{Transformed measure and mode normalization}}

\noindent \revi{The coordinate transformation carries a virtual displacement profile $\psi$ into the physical profile $u(\bm x)=\psi(F^{-1}(\bm x))$. To preserve the normalization of the plate modes, we express the virtual area element in physical coordinates:}

\begin{equation}
 d\mu_F(\bm x)=J_F(\bm X)^{-1}d^2x,
 \qquad \bm x=F(\bm X).
 \label{eq:S_transformed_measure}
\end{equation}
\revi{The virtual and transformed mode profiles therefore belong to the spaces}

\begin{equation}
 \mathscr H_0=L^2(\mathbb R^2,d^2X),
 \label{eq:S_H0}
\end{equation}

\begin{equation}
 \mathscr H_{\mathrm{out}}
 =L^2(\mathbb R^2\setminus\overline{B_a},d\mu_F),
 \label{eq:S_Hout}
\end{equation}
\revi{where $B_a=\{\bm x:|\bm x|<a\}$ is the core disk and $L^2$ denotes square-integrable profiles with the indicated measure. The coordinate map}

\begin{equation}
 (U_F\psi)(\bm x)=\psi(F^{-1}(\bm x))
 \label{eq:S_UF}
\end{equation}
\revi{preserves their norm:}

\begin{equation}
 \|U_F\psi\|_{\mathscr H_{\mathrm{out}}}^2
 =\int_{\mathbb R^2\setminus\overline{B_a}}
 |\psi(F^{-1}(\bm x))|^2J_F^{-1}d^2x
 =\int_{\mathbb R^2}|\psi(\bm X)|^2d^2X.
 \label{eq:S_UF_unitarity}
\end{equation}
\revi{This identity makes $U_F$ unitary. In physical Euclidean area, the same normalization corresponds to the transformed areal mass density $\mu J_F^{-1}$. We retain $u=U_F\psi$ as the physical displacement throughout; the measure accounts for the change in mode normalization.}

\subsection{\revi{Transformed operator and Green-function factorization}}

\noindent \revi{We define the transformed bending form by requiring it to reproduce the homogeneous plate form in virtual coordinates:}
\begin{equation}
 \revi{
 \mathfrak a_{\mathrm{out}}[U_F\phi,U_F\psi]
 =D\int_{\mathbb R^2}
 (\Delta_{\bm X}\phi)^*
 (\Delta_{\bm X}\psi)\,d^2X.
 }
 \label{eq:S_formout}
\end{equation}
\revi{Its domain is $U_FH^2(\mathbb R^2)$, where $H^2$ consists of square-integrable virtual fields whose derivatives through second order are square-integrable. Using the whole-plane virtual domain fixes the finite-energy behavior at the virtual origin. The associated spatial operator is}
\begin{equation*}
 \revi{
 A_{\mathrm{out}}
 =U_F(D\Delta_{\bm X}^2)U_F^{-1}.
 }
\end{equation*}
\revi{The physical core is specified independently by a nonnegative self-adjoint operator $A_{\mathrm{in}}$ and an areal mass density $\mu_{\mathrm{in}}>0$. We select zero interface coupling between the core and the transformed exterior. The frequency-domain operator then separates into two branches, so its inverse satisfies}
\begin{equation}
 \revi{
 G_{\mathrm{cl}}(z)
 =G_{\mathrm{in}}(z)
 \oplus U_FG_0(z)U_F^{-1},
 \qquad \operatorname{Im}z>0.
 }
 \label{eq:S_G_factorization}
\end{equation}
\revi{Here $G_{\mathrm{in}}(z)=(A_{\mathrm{in}}-\mu_{\mathrm{in}}z^2I)^{-1}$ and $G_0(z)=(D\Delta_{\bm X}^2-\mu z^2I)^{-1}$. The retarded response is obtained as $z\to\omega+i0^+$. The vanishing cross-block means that a source in one branch produces no flexural response in the other.}

\revi{Changing variables in the homogeneous Green integral gives the exterior kernel with respect to $d\mu_F$:}
\begin{equation}
 \revi{
 G_{\mathrm{out}}^{(F)}(\bm x,\bm y;\omega)
 =G_0\!\left(
 F^{-1}(\bm x),F^{-1}(\bm y);\omega
 \right).
 }
 \label{eq:S_weighted_kernel}
\end{equation}
\revi{For a physical force density $f_E$ defined per Euclidean area, the source represented in the weighted measure is $f_F=J_Ff_E$. This factor cancels $J_F^{-1}$ in $d\mu_F$, so the same kernel gives the physical point-force displacement response. When both source and observation points lie beyond the cloak, $F^{-1}$ is the identity and the response equals that of the homogeneous plate.}

\section{Exterior quantum link}

\label{sec:S_exterior_link}

\subsection{Normalized coherent and dissipative kernels}

\noindent For identical exterior probes, we define the individual radiative rate

\begin{equation}
 \gamma_0\equiv\gamma_{AA}=\gamma_{BB}
 \label{eq:S_gamma0}
\end{equation}
and the dimensionless separation

\begin{equation}
 q=k_0R_{AB},\quad k_0=k(\omega_0)
 \qquad
 R_{AB}=|\bm r_A-\bm r_B|.
 \label{eq:S_q}
\end{equation}
\revi{Using the coincidence limit in Eq.~\eqref{eq:S_G_coincident}, the decay relation in Eq.~\eqref{eq:S_gamma_G} gives $\gamma_0=\mathcal A/(4Dk_0^2)$.} Equations~\eqref{eq:S_ImG}, \eqref{eq:S_ReG}, \eqref{eq:S_gamma_G}, and \eqref{eq:S_Omega_G} then give

\begin{align}
 g(q)
 &\equiv\frac{\gamma_{AB}}{\gamma_0}
 =J_0(q),
 \label{eq:S_g}\\
 \xi(q)
 &\equiv\frac{\Omega_{AB}}{\gamma_0}
 =-\frac12
 \left[
 Y_0(q)+\frac{2}{\pi}K_0(q)
 \right].
 \label{eq:S_xi}
\end{align}
For two probes at the same physical radius $r_0>b$ and angular separation \revi{$0\leq\Delta\theta\leq\pi$},

\begin{equation}
 R_{AB}=2r_0\sin\left(\frac{|\Delta\theta|}{2}\right),
 \qquad
 q=2k_0r_0\sin\left(\frac{|\Delta\theta|}{2}\right).
 \label{eq:S_angular_q}
\end{equation}
The antipodal geometry has $\Delta\theta=\pi$ and $q=2k_0r_0$.

\subsection{Collective basis and exact amplitudes}

\noindent In the one-excitation domain, introduce

\begin{equation}
 |+\rangle=\frac{|e_Ag_B\rangle+|g_Ae_B\rangle}{\sqrt2},
 \qquad
 |-\rangle=\frac{|e_Ag_B\rangle-|g_Ae_B\rangle}{\sqrt2}.
 \label{eq:S_collective_states}
\end{equation}
The two collective states have decay rates and frequency shifts \revi{relative to $\omega_0$}

\begin{align}
 \gamma_\pm&=\gamma_0\pm\gamma_{AB}
 =\gamma_0(1\pm g),
 \label{eq:S_collective_rates}\\
 \Omega_\pm&=\mp\Omega_{AB}.
 \label{eq:S_collective_shifts}
\end{align}
For the initial state $|e_Ag_B\rangle=(|+\rangle+|-\rangle)/\sqrt2$, \revi{we work in a frame rotating at $\omega_0$ and use $\tau=\gamma_0t$. The unnormalized amplitudes of the component in which no phonon has been emitted are}

\begin{align}
 a_+(\tau)
 &=\frac{1}{\sqrt2}
 \exp\!\left[-\frac{1+g}{2}\tau+i\xi\tau\right],
 \label{eq:S_aplus}\\
 a_-(\tau)
 &=\frac{1}{\sqrt2}
 \exp\!\left[-\frac{1-g}{2}\tau-i\xi\tau\right].
 \label{eq:S_aminus}
\end{align}
Returning to the localized basis gives

\begin{align}
 a_A&=\frac{a_++a_-}{\sqrt2},
 \label{eq:S_aA}\\
 a_B&=\frac{a_+-a_-}{\sqrt2}.
 \label{eq:S_aB}
\end{align}
\revi{Their total squared norm is the probability that the excitation remains in the probes. Since emission leaves both probes in $|gg\rangle$, the unconditional receiver population is}

\begin{align}
 P_B(\tau)
 &=|a_B|^2
 \nonumber\\
 &=\frac{e^{-\tau}}{4}
 \left[
 e^{-g\tau}+e^{g\tau}
 -2\cos(2\xi\tau)
 \right]
 \nonumber\\
 &=
 \frac{e^{-\tau}}{2}
 \left[
 \cosh(g\tau)-\cos(2\xi\tau)
 \right].
 \label{eq:S_PB}
\end{align}

\noindent After tracing over the emitted field, the two-qubit state has support on $|eg\rangle$, $|ge\rangle$, and $|gg\rangle$. \revi{The coherence between the single-excitation states is $\rho_{eg,ge}=a_Aa_B^*$. Since the doubly excited state is unoccupied, the Wootters concurrence reduces to}

\begin{equation}
 C_{AB}=2|a_Aa_B^*|.
 \label{eq:S_C_start}
\end{equation}
Using Eqs.~\eqref{eq:S_aplus}--\eqref{eq:S_aB},

\begin{align}
 4|a_Aa_B^*|^2
 &=e^{-2\tau}
 \left[
 \sinh^2(g\tau)+\sin^2(2\xi\tau)
 \right],
 \label{eq:S_C_algebra}
\end{align}
and hence

\begin{equation}
 C_{AB}(\tau)
 =e^{-\tau}
 \sqrt{\sinh^2(g\tau)+\sin^2(2\xi\tau)}.
 \label{eq:S_CAB}
\end{equation}

\subsection{Geometric selection of the cross channel}

\noindent The dissipative cross coupling vanishes at zeros of $J_0(q)$. The first positive zero is

\begin{equation}
 J_0(q_{\mathrm{coh}})=0,
 \qquad
 \revi{q_{\mathrm{coh}}\simeq2.40483}.
 \label{eq:S_qcoh}
\end{equation}
At this point $\gamma_{AB}=0$ but $\Omega_{AB}\ne0$, so the cross interaction is purely coherent. Conversely, the coherent cross-coupling vanishes when

\begin{equation}
 Y_0(q_{\mathrm{dis}})
 +\frac{2}{\pi}K_0(q_{\mathrm{dis}})=0,
 \qquad
 \revi{q_{\mathrm{dis}}\simeq3.97585}.
 \label{eq:S_qdis}
\end{equation}
Here $\Omega_{AB}=0$ but $\gamma_{AB}\ne0$, giving a purely dissipative cross interaction. The terms "purely coherent" and "purely dissipative" refer only to the cross coupling; the individual decay $\gamma_0$ remains in both cases.

\section{Collapse of reservoir distance}

\label{sec:S_distance}

\subsection{Physical and virtual separations}

\noindent Consider a physical circle in the cloak annulus,

\begin{equation}
 r_h=a+(b-a)\delta,
 \qquad 0<\delta<1.
 \label{eq:S_rh}
\end{equation}
Equation~\eqref{eq:S_inverse_map} assigns it the virtual radius

\begin{equation}
 \varrho_h=\frac{b}{b-a}(r_h-a)=b\delta.
 \label{eq:S_varrhoh}
\end{equation}
\newpage \noindent 
Two points on this circle at angular separation $\Delta\theta$ have physical chord length

\begin{equation}
 d_{\mathrm{phys}}
 =2r_h\sin\left(\frac{|\Delta\theta|}{2}\right),
 \label{eq:S_dphys}
\end{equation}
whereas the transformed Green kernel samples the virtual chord

\begin{equation}
 d_{\mathrm v}
 =2\varrho_h\sin\left(\frac{|\Delta\theta|}{2}\right).
 \label{eq:S_dvirtual}
\end{equation}
For fixed $\Delta\theta\ne0$,

\begin{equation}
 d_{\mathrm{phys}}\longrightarrow
 2a\sin\left(\frac{|\Delta\theta|}{2}\right),
 \qquad
 d_{\mathrm v}\longrightarrow0
 \quad(\delta\to0).
 \label{eq:S_distance_limit}
\end{equation}
\revi{The ring retains a finite limiting circumference $2\pi a$, but every pair of points samples a Green function approaching the same coincidence value.}

\subsection{Normalized pair kernel}

\noindent The normalized annular kernel follows directly from the physical displacement kernel in \revi{Eq.~\eqref{eq:S_weighted_kernel}}:

\begin{equation}
 \operatorname{Im}G_{\mathrm{out}}^{(F)}
 (\bm r_j,\bm r_n;\omega_0)
 =\operatorname{Im}G_0(d_{\mathrm v};\omega_0),
 \label{eq:S_annulus_weighted_ImG}
\end{equation}
because \(F^{-1}(\bm r_j)\) and \(F^{-1}(\bm r_n)\) lie on the virtual circle of radius \(\varrho_h\). \revi{For identical scalar displacement couplings, the common single-emitter flexural decay rate is $\gamma_h=\gamma_{jj}=\gamma_0$. Dividing the cross rate by this local rate and using Eq.~\eqref{eq:S_ImG} gives}

\begin{equation}
 \frac{\gamma_{jn}}{\gamma_h}
 =J_0(k_0d_{\mathrm v})
 =J_0\!\left[
 2q_h\sin\left(\frac{|\theta_j-\theta_n|}{2}\right)
 \right],
 \qquad
 q_h=k_0\varrho_h.
 \label{eq:S_horizon_kernel}
\end{equation}
For two antipodal emitters, $d_{\mathrm v}=2\varrho_h$, and

\begin{align}
 \frac{\gamma_+}{\gamma_h}
 &=1+J_0(2q_h),
 \label{eq:S_horizon_plus}\\
 \frac{\gamma_-}{\gamma_h}
 &=1-J_0(2q_h).
 \label{eq:S_horizon_minus}
\end{align}
Using

\begin{equation}
 J_0(z)=1-\frac{z^2}{4}
 +\frac{z^4}{64}+\mathcal O(z^6),
 \label{eq:S_J0_small}
\end{equation}
we obtain

\begin{align}
 \frac{\gamma_+}{\gamma_h}
 &=2-q_h^2+\frac{q_h^4}{4}
 +\mathcal O(q_h^6),
 \label{eq:S_plus_small}\\
 \frac{\gamma_-}{\gamma_h}
 &=q_h^2-\frac{q_h^4}{4}
 +\mathcal O(q_h^6).
 \label{eq:S_minus_small}
\end{align}
\revi{The symmetric state approaches the superradiant decay rate $2\gamma_h$, and the antisymmetric state becomes radiatively dark even though the physical separation approaches $2a$. This is the two-emitter Dicke limit} \cite{dicke1954}. Relative to the local lifetime $T_h=\gamma_h^{-1}$,

\begin{equation}
 \frac{T_-}{T_h}
 =\frac{\gamma_h}{\gamma_-}
 =q_h^{-2}\left[1+\frac{q_h^2}{4}
 +\mathcal O(q_h^4)\right].
 \label{eq:S_dark_lifetime}
\end{equation}

\section{Collective angular-mode spectrum}

\label{sec:S_ring}

\subsection{Circulant decay matrix}

\noindent Place an integer number \(N\ge2\) of identical emitters uniformly on the circle $r=r_h$ at

\begin{equation}
 \theta_j=\frac{2\pi j}{N},
 \qquad
 j=0,\ldots,N-1.
 \label{eq:S_ring_positions}
\end{equation}
Their decay matrix \(\bm\gamma=(\gamma_{jn})_{j,n=0}^{N-1}\) is

\begin{equation}
 \gamma_{jn}
 =\gamma_hJ_0\!\left[
 2q_h\sin\left(\frac{\theta_j-\theta_n}{2}\right)
 \right].
 \label{eq:S_ring_matrix}
\end{equation}
\revi{Since $J_0$ is even, the matrix elements depend only on $j-n$ modulo $N$, so the matrix is circulant.} Its normalized eigenvectors are the angular spin waves, \revi{which distribute the excitation equally around the ring with a phase increment $2\pi\ell/N$ between neighboring emitters:}

\begin{equation}
 |\ell\rangle
 =\frac{1}{\sqrt N}
 \sum_{j=0}^{N-1}
 e^{i\ell\theta_j}|e_j\rangle,
 \qquad
 \ell=0,\ldots,N-1,
 \label{eq:S_spinwaves}
\end{equation}
where $|e_j\rangle$ denotes the state in which emitter $j$ is excited, and all others are in their ground states.

\subsection{Graf addition theorem}

\noindent \revi{Graf's addition theorem expands the equal-radius decay kernel in angular harmonics:}

\begin{equation}
 J_0\!\left[
 2q_h\sin\left(\frac{\Delta\theta}{2}\right)
 \right]
 =\sum_{m=-\infty}^{\infty}
 J_m(q_h)^2e^{im\Delta\theta}.
 \label{eq:S_Graf}
\end{equation}
The decay eigenvalue of mode $\ell$ is

\begin{align}
 \Gamma_\ell
 &=\sum_{n=0}^{N-1}
 \gamma_{0n}e^{i\ell\theta_n}
 \nonumber\\
 &=\gamma_h
 \sum_{m\in\mathbb Z}J_m(q_h)^2
 \sum_{n=0}^{N-1}e^{i(\ell-m)\theta_n}.
 \label{eq:S_Gamma_intermediate}
\end{align}
\revi{At the emitter positions, angular harmonics whose indices differ by a multiple of $N$ have identical phases. The discrete Fourier sum therefore selects those with $m=\ell+pN$:}

\begin{equation}
 \sum_{n=0}^{N-1}e^{i(\ell-m)\theta_n}
 =N\sum_{p\in\mathbb Z}\delta_{m,\ell+pN}.
 \label{eq:S_DFT_selection}
\end{equation}
Substitution into Eq.~\eqref{eq:S_Gamma_intermediate} yields the exact spectrum

\begin{equation}
 \Gamma_\ell
 =N\gamma_h
 \sum_{p=-\infty}^{\infty}
 J_{\ell+pN}(q_h)^2.
 \label{eq:S_Gamma_exact}
\end{equation}
The sum is absolutely convergent for finite $q_h$, which justifies exchanging the integer sum with the finite Fourier sum. Two checks follow immediately. Every \(\Gamma_\ell\) is nonnegative, as required for a decay matrix, and the Bessel identity \(\sum_{m\in\mathbb Z}J_m(q_h)^2=1\) gives

\begin{equation}
 \sum_{\ell=0}^{N-1}\Gamma_\ell
 =N\gamma_h
 =\operatorname{Tr}\bm\gamma.
 \label{eq:S_spectrum_trace}
\end{equation}

\subsection{Rank-one boundary limit}

\noindent \revi{In the boundary limit $q_h\to0$, the Bessel functions approach}

\begin{equation}
 J_m(0)=\delta_{m0}.
 \label{eq:S_Jm_zero}
\end{equation}
\revi{Only the $\ell=0$ mode contains an index $\ell+pN=0$, so}

\begin{equation}
 \Gamma_0\longrightarrow N\gamma_h,
 \qquad
 \Gamma_{\ell\ne0}\longrightarrow0.
 \label{eq:S_rank_one_limit}
\end{equation}
Equivalently, Eq.~\eqref{eq:S_ring_matrix} becomes

\begin{equation}
 \bm\gamma
 \longrightarrow
 \gamma_h
 \begin{pmatrix}
 1&1&\cdots&1\\
 1&1&\cdots&1\\
 \vdots&\vdots&\ddots&\vdots\\
 1&1&\cdots&1
 \end{pmatrix},
 \label{eq:S_rank_one_matrix}
\end{equation}
which has rank one. \revi{The limiting dissipator can therefore be written using a single collective jump operator,}

\begin{equation}
 L_h=\sqrt{\gamma_h}\sum_{j=0}^{N-1}\sigma_j^-.
 \label{eq:S_collective_jump}
\end{equation}
For a single-excitation state

\begin{equation}
 |\psi_D\rangle=\sum_{j=0}^{N-1}d_j|e_j\rangle,
 \qquad
 \sum_{j=0}^{N-1}|d_j|^2=1,
 \label{eq:S_dark_state}
\end{equation}
one finds

\begin{equation}
 L_h|\psi_D\rangle
 =\sqrt{\gamma_h}
 \left(\sum_{j=0}^{N-1}d_j\right)|g\cdots g\rangle.
 \label{eq:S_jump_dark}
\end{equation}
\revi{The emission amplitudes into this collective channel cancel when}

\begin{equation}
 \sum_{j=0}^{N-1}d_j=0.
 \label{eq:S_dark_condition}
\end{equation}
\revi{This condition defines an $(N-1)$-dimensional dark subspace in the single-excitation limit}, with respect to the transformed flexural radiation channel.

\subsection{Finite-distance hierarchy}

\noindent For \(m\in\mathbb Z\) and \(q_h\ll1\), the squared Bessel amplitude has the expansion

\begin{equation}
 J_m(q_h)^2
 =\frac{1}{(|m|!)^2}
 \left(\frac{q_h}{2}\right)^{2|m|}
 +\mathcal O(q_h^{2|m|+2}),
 \label{eq:S_Jm_small}
\end{equation}
where \(J_{-m}(q_h)^2=J_m(q_h)^2\). 
\newpage
\noindent We define

\begin{equation}
 \bar\ell=\min_{p\in\mathbb Z}|\ell+pN|.
 \label{eq:S_lbar}
\end{equation}
\revi{This is the smallest angular harmonic order contributing to mode $\ell$.} The smallest-order term in Eq.~\eqref{eq:S_Gamma_exact} then gives

\begin{equation}
 \frac{\Gamma_\ell}{N\gamma_h}
 =
 \nu_\ell
 \frac{1}{(\bar\ell!)^2}
 \left(\frac{q_h}{2}\right)^{2\bar\ell}
 +\mathcal O(q_h^{2\bar\ell+2}),
 \label{eq:S_hierarchy_prefactor}
\end{equation}
where

\begin{equation}
 \nu_\ell=
 \begin{cases}
 2,&N\ \text{even and }\ell=N/2,\\
 1,&\text{otherwise}.
 \end{cases}
 \label{eq:S_mode_degeneracy}
\end{equation}
The factor of two occurs only when the two \revi{angular harmonics} \(m=\pm N/2\) have the same minimal order. Since

\begin{equation}
 q_h=k_0b\delta
 =\frac{k_0b}{b-a}(r_h-a),
 \label{eq:S_qh_distance}
\end{equation}
the leading radiative widths obey \revi{the scaling}

\begin{equation}
 \frac{\Gamma_\ell}{\gamma_h}
 \propto(r_h-a)^{2\bar\ell}.
 \label{eq:S_hair_hierarchy}
\end{equation}
\revi{Here $N$ and $\omega_0$ are held fixed as $r_h\to a^+$. Higher angular orders therefore become radiatively dark more rapidly as the ring approaches the inner boundary. In the ideal displacement model used here, $\gamma_h=\gamma_0$, so the same powers also govern the absolute widths at fixed emitter coupling.}

\section{Correlation and nonlocality flow}

\label{sec:S_information}

\subsection{Amplitude-damping state}

\noindent Let an interior qubit $I$ and an exterior qubit $O$ initially share

\begin{equation}
 |\Psi(0)\rangle
 =\frac{|e_Ig_O\rangle+|g_Ie_O\rangle}{\sqrt2}
 \otimes|0_{\mathcal E}\rangle.
 \label{eq:S_initial_Bell}
\end{equation}
This is a pre-existing resource prepared before isolation or through controls independent of the transformed flexural bath. The factorization in Eq.~\eqref{eq:S_G_factorization} prevents the exterior flexural bath from driving $I$. We take $I$ to be long-lived over the protocol time and let $O$ decay at a rate $\gamma_0$. \revi{In the interaction picture, the exterior one-excitation evolution is}

\begin{align}
 |e_O,0_{\mathcal E}\rangle
 &\longrightarrow
 c(\tau)|e_O,0_{\mathcal E}\rangle
 +s(\tau)|g_O,1_{\mathcal E}(\tau)\rangle,
 \label{eq:S_amplitude_map}\\
 c(\tau)&=e^{-\tau/2},
 \label{eq:S_c}\\
 s(\tau)&=\sqrt{1-e^{-\tau}},
 \label{eq:S_s}\\
 \tau&=\gamma_0t.
 \label{eq:S_tau}
\end{align}
The emitted packet is normalized and may be \revi{expanded in reservoir modes} as

\begin{equation}
 s(\tau)|1_{\mathcal E}(\tau)\rangle
 =\sum_{\bm k\ne\bm0}c_{\bm k}(\tau)|1_{\bm k}\rangle,
 \qquad
 \sum_{\bm k\ne\bm0}|c_{\bm k}(\tau)|^2=s(\tau)^2.
 \label{eq:S_packet}
\end{equation}
Here \(|0_{\mathcal E}\rangle\) is the exterior-reservoir vacuum and

\begin{equation}
 |1_{\bm k}\rangle
 =\hat a_{\bm k}^\dagger|0_{\mathcal E}\rangle,
 \qquad
 |1_{\mathcal E}(\tau)\rangle
 =\frac{1}{s(\tau)}
 \sum_{\bm k\ne\bm0}c_{\bm k}(\tau)|1_{\bm k}\rangle
 \label{eq:S_packet_definition}
\end{equation}
for \(s(\tau)>0\). \revi{At $\tau=0$, the one-phonon branch has zero amplitude, so the normalized packet need not be defined there.} Orthogonality of the one-phonon modes makes \(\langle1_{\mathcal E}(\tau)|1_{\mathcal E}(\tau)\rangle=1\). After absorbing an irrelevant local phase into the emitted branch, the full state is

\begin{equation}
 |\Psi(\tau)\rangle
 =\frac{1}{\sqrt2}
 \left[
 |e_Ig_O,0_{\mathcal E}\rangle
 +c|g_Ie_O,0_{\mathcal E}\rangle
 +s|g_Ig_O,1_{\mathcal E}\rangle
 \right].
 \label{eq:S_W}
\end{equation}
Normalization follows directly from $c^2+s^2=1$. \revi{At each time, only the reservoir vacuum and the emitted one-phonon packet are occupied. Their span therefore provides an effective reservoir qubit for the correlation calculations below.}

\subsection{Reduced states}

\noindent \revi{For the effective reservoir qubit, we identify $|g\rangle_{\mathcal E}\equiv|0_{\mathcal E}\rangle$ and $|e\rangle_{\mathcal E}\equiv|1_{\mathcal E}(\tau)\rangle$.} In the ordered two-qubit basis $\{|gg\rangle,|ge\rangle,|eg\rangle,|ee\rangle\}$, \revi{tracing out the remaining subsystem in Eq.~\eqref{eq:S_W}} gives

\begin{equation}
 \rho_{IO}
 =\frac12
 \begin{pmatrix}
 s^2&0&0&0\\
 0&c^2&c&0\\
 0&c&1&0\\
 0&0&0&0
 \end{pmatrix},
 \label{eq:S_rho_IO}
\end{equation}

\begin{equation}
 \rho_{I\mathcal E}
 =\frac12
 \begin{pmatrix}
 c^2&0&0&0\\
 0&s^2&s&0\\
 0&s&1&0\\
 0&0&0&0
 \end{pmatrix},
 \label{eq:S_rho_IE}
\end{equation}
and

\begin{equation}
 \rho_{O\mathcal E}
 =\frac12
 \begin{pmatrix}
 1&0&0&0\\
 0&s^2&cs&0\\
 0&cs&c^2&0\\
 0&0&0&0
 \end{pmatrix}.
 \label{eq:S_rho_OE}
\end{equation}
Each matrix is Hermitian, has unit trace, and is positive semidefinite.

\subsection{Pairwise concurrences}

\noindent For a two-qubit state \(\rho\), Wootters concurrence is

\begin{equation}
 C(\rho)
 =\max\{0,\sqrt{\lambda_1}-\sqrt{\lambda_2}
 -\sqrt{\lambda_3}-\sqrt{\lambda_4}\},
 \label{eq:S_Wootters_general}
\end{equation}
where \(\lambda_1\ge\lambda_2\ge\lambda_3\ge\lambda_4\) are the eigenvalues of

\begin{equation}
 \rho(\sigma_y\otimes\sigma_y)\rho^*
 (\sigma_y\otimes\sigma_y),
 \label{eq:S_spin_flipped_product}
\end{equation}
with \(\sigma_y\) the Pauli \(y\) matrix and complex conjugation taken in the computational basis \cite{wootters1998}. 
\newpage \noindent For an \(X\) state, \revi{whose nonzero entries lie on the diagonal and antidiagonal,} this definition reduces \revi{in the chosen basis} to

\begin{equation}
 C=2\max\left\{
 0,\,
 |\rho_{23}|-\sqrt{\rho_{11}\rho_{44}},\,
 |\rho_{14}|-\sqrt{\rho_{22}\rho_{33}}
 \right\}.
 \label{eq:S_X_concurrence}
\end{equation}
Applying Eq.~\eqref{eq:S_X_concurrence} to Eqs.~\eqref{eq:S_rho_IO}--\eqref{eq:S_rho_OE} gives

\begin{equation}
 C_{IO}=c,\qquad
 C_{I\mathcal E}=s,\qquad
 C_{O\mathcal E}=cs.
 \label{eq:S_concurrences}
\end{equation}
Because $c^2+s^2=1$,

\begin{equation}
 C_{IO}^2+C_{I\mathcal E}^2=1.
 \label{eq:S_monogamy_transfer}
\end{equation}
At $\tau=0$, the interior qubit is maximally entangled with $O$. As $\tau\to\infty$, $O$ \revi{factors out in} its ground state, and the interior qubit is maximally entangled with the emitted wave packet.

\subsection{Mutual information}

\noindent For a subsystem \(X\) with reduced state \(\rho_X\), the von Neumann entropy in bits and the mutual information are

\begin{equation}
 S_X=-\operatorname{Tr}(\rho_X\log_2\rho_X),
 \qquad
 I(X{:}Y)=S_X+S_Y-S_{XY}.
 \label{eq:S_entropy_MI_definitions}
\end{equation}
\revi{In the respective $\{|g\rangle,|e\rangle\}$ bases, the single-system reduced states are}

\begin{align}
 \revi{\rho_I}
 &=\revi{\frac12
 \begin{pmatrix}
 1&0\\
 0&1
 \end{pmatrix}},
 \label{eq:S_spec_I}\\
 \revi{\rho_O}
 &=\revi{
 \begin{pmatrix}
 1-c^2/2&0\\
 0&c^2/2
 \end{pmatrix}},
 \label{eq:S_spec_O}\\
 \revi{\rho_{\mathcal E}}
 &=\revi{
 \begin{pmatrix}
 1-s^2/2&0\\
 0&s^2/2
 \end{pmatrix}}.
 \label{eq:S_spec_E}
\end{align}
\revi{Their diagonal entries are the eigenvalues needed to evaluate the entropies. Defining the binary entropy}

\begin{equation}
 h_2(x)=-x\log_2x-(1-x)\log_2(1-x),
 \label{eq:S_binary_entropy}
\end{equation}
with the continuous endpoint convention $0\log_20=0$, \revi{we obtain}

\begin{align}
 S_I&=1,
 \label{eq:S_entropy_I}\\
 S_O&=h_2(c^2/2),
 \label{eq:S_entropy_O}\\
 S_{\mathcal E}&=h_2(s^2/2).
 \label{eq:S_entropy_E}
\end{align}
Since the global state $IO\mathcal E$ is pure,

\begin{equation}
 S_{IO}=S_{\mathcal E},
 \qquad
 S_{I\mathcal E}=S_O.
 \label{eq:S_pure_entropies}
\end{equation}
The mutual information is therefore

\begin{align}
 I(I{:}O)
 &=1+h_2(c^2/2)-h_2(s^2/2),
 \label{eq:S_MI_IO}\\
 I(I{:}\mathcal E)
 &=1+h_2(s^2/2)-h_2(c^2/2).
 \label{eq:S_MI_IE}
\end{align}
\newpage \noindent Adding the two expressions gives

\begin{equation}
 I(I{:}O)+I(I{:}\mathcal E)=2S_I=2\ \mathrm{bits}.
 \label{eq:S_MI_sum}
\end{equation}
\revi{The constant sum follows from global purity and the unchanged interior entropy $S_I=1$.} At

\begin{equation}
 \tau_\times=\ln2,
 \qquad
 c^2=s^2=\frac12,
 \label{eq:S_crossing_time}
\end{equation}
the two mutual informations are equal to one bit.

\subsection{Optimized CHSH parameters}

\noindent Let \(\bm\sigma=(\sigma_x,\sigma_y,\sigma_z)\) denote the Pauli vector. \revi{The unit vectors $\bm a,\bm a',\bm b,\bm b'\in\mathbb R^3$ specify two local measurement directions for each qubit, with outcomes $\pm1$. The corresponding Clauser--Horne--Shimony--Holt (CHSH) operator is}

\begin{equation}
 \widehat{\mathcal B}
 =\bm a\cdot\bm\sigma\otimes
 (\bm b+\bm b')\cdot\bm\sigma
 +\bm a'\cdot\bm\sigma\otimes
 (\bm b-\bm b')\cdot\bm\sigma.
 \label{eq:S_CHSH_operator}
\end{equation}
The optimized CHSH parameter is

\begin{equation}
 \mathcal B^{\max}(\rho)
 =\max_{\bm a,\bm a',\bm b,\bm b'}
 \left|\operatorname{Tr}(\rho\widehat{\mathcal B})\right|,
 \label{eq:S_CHSH_definition}
\end{equation}
and any local hidden-variable model obeys \(\mathcal B^{\max}\le2\). For a two-qubit state \(\rho\), define the correlation matrix

\begin{equation}
 T_{\alpha\beta}
 =\operatorname{Tr}
 \left[
 \rho\,\sigma_\alpha\otimes\sigma_\beta
 \right],
 \qquad
 \alpha,\beta\in\{x,y,z\}.
 \label{eq:S_Tmatrix}
\end{equation}
The Horodecki criterion gives \cite{horodecki1995}

\begin{equation}
 \mathcal B^{\max}
 =2\sqrt{m_1+m_2},
 \label{eq:S_Horodecki}
\end{equation}
where \(T^{\mathsf T}\) is the transpose of \(T\), and $m_1$ and $m_2$ are the two largest eigenvalues of $T^{\mathsf T}T$.

For $\rho_{IO}$ in Eq.~\eqref{eq:S_rho_IO},

\begin{equation}
 T_{IO}=\operatorname{diag}(c,c,-c^2).
 \label{eq:S_T_IO}
\end{equation}
Since $0\le c\le1$, the two largest eigenvalues of $T_{IO}^{\mathsf T}T_{IO}$ are $c^2$ and $c^2$. Thus

\begin{equation}
 \mathcal B_{IO}^{\max}=2\sqrt2\,c.
 \label{eq:S_B_IO}
\end{equation}
Similarly,

\begin{equation}
 T_{I\mathcal E}=\operatorname{diag}(s,s,-s^2),
 \label{eq:S_T_IE}
\end{equation}
and

\begin{equation}
 \mathcal B_{I\mathcal E}^{\max}=2\sqrt2\,s.
 \label{eq:S_B_IE}
\end{equation}
Consequently,

\begin{equation}
 \left(\mathcal B_{IO}^{\max}\right)^2
 +\left(\mathcal B_{I\mathcal E}^{\max}\right)^2
 =8.
 \label{eq:S_CHSH_sum}
\end{equation}
The \(IO\) pair violates the local bound when \(c^2>1/2\), or \(\tau<\ln2\). The \(I\mathcal E\) pair violates it when \(s^2>1/2\), or \(\tau>\ln2\). At \(\tau=\ln2\), both parameters equal \(2\). \revi{Both optima are attained with the same observables $\sigma_x$ and $\sigma_y$ on $I$, paired with $(\sigma_x+\sigma_y)/\sqrt2$ and $(\sigma_x-\sigma_y)/\sqrt2$ on the other subsystem.} The two optimized values therefore saturate the shared-party CHSH monogamy bound throughout the protocol \cite{toner2006}. \revi{Testing the interior--radiation pair requires coherent, mode-selective measurements in the effective vacuum--one-phonon subspace associated with $|1_{\mathcal E}(\tau)\rangle$. If components of the emitted packet are inaccessible and traced out, the observable Bell parameter must instead be calculated from the accessible reduced state.}

\section{Finite interior lifetime and incomplete collection}

\label{sec:S_robustness}

\noindent \revi{We retain the dynamical separation of the interior and exterior flexural branches and allow the interior qubit to undergo independent, unmonitored amplitude damping at rate}

\begin{equation}
 \gamma_I=\epsilon\gamma_0,
 \qquad
 \epsilon\ge0.
 \label{eq:S_epsilon}
\end{equation}
\revi{Let $\eta\in[0,1]$ be the fraction of the emitted one-phonon probability collected into a resolved mode $\mathcal E_{\mathrm{col}}$. Tracing over the interior loss channel, the exterior emitter, and the uncollected radiation gives}

\begin{equation}
 \revi{C_{I\mathcal E_{\mathrm{col}}}(\tau;\epsilon,\eta)}
 =\sqrt{\eta}\,
 e^{-\epsilon\tau/2}
 \sqrt{1-e^{-\tau}}.
 \label{eq:S_leakage_concurrence}
\end{equation}
\revi{Exterior emission builds entanglement with the collected radiation, and interior relaxation removes it. For $\epsilon>0$ and $\eta>0$, their competition gives a finite optimal time, obtained by maximizing the squared concurrence:}

\begin{equation}
 \tau_*=\ln\left(1+\epsilon^{-1}\right).
 \label{eq:S_tau_star}
\end{equation}
\revi{For $\epsilon=0$, the concurrence instead increases monotonically toward $\sqrt{\eta}$.}

\end{document}

%% file: Manuscript.bbl
%